\documentclass[10pt,twocolumn]{article}

\usepackage[margin=0.70in,columnsep=0.22in]{geometry}
\usepackage{newtxtext,newtxmath}
\usepackage{amsmath}
\usepackage{booktabs}
\usepackage{multirow}
\usepackage{array}
\usepackage{microtype}
\usepackage{xcolor}
\usepackage{graphicx}
\usepackage{pgfplots}
\pgfplotsset{compat=1.18}
\usepackage{algorithm}
\usepackage[noend]{algpseudocode}
\usepackage[hidelinks]{hyperref}
\usepackage[capitalize,noabbrev]{cleveref}
\usepackage{titlesec}
\usepackage{enumitem}
\usepackage{listings}

\newcommand{\mlx}{MLX}
\newcommand{\steel}{\texttt{steel}}
\newcommand{\mps}{\texttt{MPSMatrixMultiplication}}
\newcommand{\mpsgraph}{\texttt{MPSGraph}}
\newcommand{\accel}{Accelerate}
\newcommand{\mlxlm}{\texttt{mlx-lm}}
\newcommand{\llamathree}{Meta-Llama-3.1-8B-Instruct}
\newcommand{\llamathreeshort}{Llama-3}
\newcommand{\qwentwentyseven}{Qwen3.8-27B}
\newcommand{\kslinear}{\texttt{SWLinear}}
\newcommand{\ksqlinear}{\texttt{SWQuantizedLinear}}
\newcommand{\dropks}{DropSW}
\newcommand{\mOne}{M1~Pro}
\newcommand{\mFour}{M4~Pro}
\newcommand{\bos}{\texttt{<bos>}}

\definecolor{cNative}{HTML}{6C757D}
\definecolor{cPure}{HTML}{2B6CB0}
\definecolor{cKS}{HTML}{1B7F5C}
\definecolor{cBF}{HTML}{C05621}

\titlespacing*{\section}{0pt}{8pt plus 2pt minus 2pt}{3pt plus 1pt}
\titlespacing*{\subsection}{0pt}{6pt plus 1pt minus 1pt}{2pt plus 1pt}
\setlist[itemize]{noitemsep, topsep=2pt, leftmargin=1.2em}
\setlist[enumerate]{noitemsep, topsep=2pt, leftmargin=1.4em}
\algrenewcommand\algorithmicindent{1.0em}
\title{\vspace{-1.2em}\Large\bfseries Strassen--Winograd Matrix Multiplies and
  Apple Silicon:\\
Two Fast Things That Go Fast Together}

\author{
  David G. Andersen\\
  Carnegie Mellon University Parallel Data Lab
}
\date{}

\begin{document}
\maketitle

\begin{abstract}
Matrix multiplication accounts for 84--94\% of prompt-processing (prefill)
runtime in local large language model (LLM) serving on Apple Silicon.
Unified-memory Apple \mOne{}--\mFour{} systems are designed with a
relatively balanced compute/memory bandwidth ratio that makes
using Strassen-Winograd-style sub-cubic matrix multiplication algorithms
worthwhile: These algorithms reduce total computation at the expense of
extra memory traffic. 

\dropks{} is a lightweight wrapper around system GEMM libraries
  that speeds large (roughly 2,048 x 2,048 and larger) matrix multiplies.
  It combines an optimized Strassen-Winograd implementation with LLM-specific
  folding of dequantization into adjacent operators, and corrects an important
  source of numerical error to which SW algorithms are vulnerable at low
  precision by selectively peeling rows with large values (\bos{} peeling).

End to end in \mlxlm{}, \dropks{} reduces time-to-first token, or TTFT, in
\llamathree{} by $5.5\text{--}12.3\%$.
On 4-bit and 8-bit quantized 8B (Llama-3) and 27B (Qwen 3.8) models, the
combination of techniques it provides reduces TTFT by
$8.5\text{--}20\%$ while preserving corpus perplexity and token agreement.
\end{abstract}

\section{Introduction}
\label{sec:intro}

The Transformer-based large language models (LLMs) powering today's approaches
to AI tokenize an input stream, and then process these tokens in two phases.
In the first, termed \emph{prefill}, an entire prompt is processed at once.
This prompt may consist of a few thousand tokens, and as a result,
components of the prefill phase can be computed as large batch matrix
multiplies.  Following prefill, new tokens are generated one-at-a-time during
the autoregressive \emph{decode} phase.
For local serving where only one or a few parallel requests
are available to process, decode is often memory bandwidth-bound, and
the prefill phase is typically
compute-bound.  On
Apple's \mOne{} and \mFour{} GPUs, for example, the matrix multiplies (GEMMs) account
for 84--94\% of the time-to-first-token processing time, or TTFT, for
prompts ranging from 2K to 8K tokens.

State-of-the-art linear algebra libraries such as cuBLAS~\cite{nvidia2026cublas} and Apple's Metal and \mlx{}~\cite{hannun2023mlx} backends execute matrix multiplication via cache- and register-blocked $O(n^3)$ algorithms.
Strassen~\cite{strassen1969gaussian} showed in 1969 that $2\times 2$ block multiplication requires 7 rather than 8 sub-multiplications ($O(n^{\log_2 7}) \approx O(n^{2.81})$), and Winograd's 15-addition variant~\cite{winograd1971multiplication,probert1976additive,husslederman1996implementation} achieves the minimum additive complexity in the standard matrix basis.\footnote{Throughout this paper, we write \emph{Strassen--Winograd} (\emph{SW}) for Winograd's 15-addition scheme, \emph{classic Strassen} for Strassen's 18-addition original, and \emph{Strassen-family} for general $2\times 2$ bilinear schemes.}

Strassen-family algorithms offer a tempting asymptotic speedup, but their
attractiveness is balanced by two drawbacks that make them rarely used in
today's LLM backends. First, at low precisions,
which are popular for model serving, they introduce numerical problems when
some rows contain large values. And second, while they save overall operations,
they add extra addition/subtraction operations that consume memory bandwidth,
and so practical CPU implementations have long switched from Strassen-Winograd (SW) to cubic GEMM
once block sizes drop below
64--4096~\cite{husslederman1996implementation,dalberto2007adaptive,benson2015framework,huang2016strassen}.
Specialized tensor cores enable
GPUs to operate at extremely high compute-to-bandwidth ratios (their ``ridge
point'' $R$, roughly $150\text{--}300$~FLOPs/byte), which make Strassen's extra
$O(n^2)$ memory passes cost more time than the saved multiplications unless
fused inside custom CUDA micro-kernels, as in Microsoft Research's
SubCuber~\cite{subcuber2025}.

Apple Silicon integrates CPU, GPU, and Neural Engine cores onto a single die (or multi-die package on Max and Ultra tiers) sharing unified DRAM.
Because the GPU can address tens or hundreds of gigabytes of system memory
directly---far more than comparably priced consumer GPUs
(\cref{tab:roofline})---Apple Silicon Macs are popular for serving 8B--70B+ local LLMs, while their lower raw GPU FLOP/s relative to memory bandwidth leaves large matrix multiplies compute-bound.

Our key observation is that because these unified-memory Apple
M1--M4 GPUs operate at a much lower ridge point ($R \approx
23\text{--}28$~FLOPs/byte), a thin in-place Strassen-Winograd wrapper atop Apple's
unmodified GEMM libraries beats cubic multiplication starting near $N \approx
2{,}000$---well below the matrix dimensions of 8B--27B LLM prefill---without
custom GEMM micro-kernels or extra permanent weight RAM.
Combined with a technique to separate rows that create numerically problematic
floating point values, this acceleration,
in the form of a drop-in library called \dropks{}, can
directly speed up the prefill phase of LLM processing, reducing TTFT.
\footnote{Sparse mixture-of-experts (MoE) models are also popular on unified-memory Macs
because routing activates only a fraction of parameters per token, accelerating
bandwidth-bound decode. Unfortunately, speeding up large matrix multiplies does
not help here.}

Because the on-die GPU sustains roughly $2\times$ higher GEMM throughput than
the CPU on the same unified memory pool, macOS LLM serving runs primarily on the GPU.
Apple provides three GPU GEMM backends: MPS, the Metal Performance Shaders,
via \mps{}; the \mpsgraph{} compiler layered over MPS primitives; and \mlx{}~\cite{hannun2023mlx}, whose \steel{} template library of \texttt{simdgroup\_matrix} kernels powers \mlxlm{}, LM-Studio's \texttt{mlx-engine}, Ollama's MLX runner, \texttt{vllm-mlx}, and \texttt{exo}.\footnote{\texttt{llama.cpp}~\cite{gerganov2023llamacpp} uses its own \texttt{ggml-metal} kernels.}
All of these stacks execute standard $O(n^3)$ tiled GEMMs. We show the following
section why and how \dropks{} can effectively wrap these existing primitives,
before describing its implementation and evaluation on two popular language
models, Llama-3.1 and Qwen-3.8, along with a microbenchmark-based exploration of
its behavior.

\section{Obstacles to Practical GPU Strassen-Winograd}
\label{sec:obstacles}

Turning SW's $7/8$ multiplication reduction into wall-clock LLM speedups faces four obstacles:
\begin{enumerate}
  \item \textbf{Scalar non-FMA overhead at small block sizes:} Standard $2\times 2$ multiplication maps cleanly onto 8 fused multiply-add (FMA) instructions, whereas SW replaces one multiply with 15 standalone additions (22 scalar ops vs.\ 12) that cannot exploit FMA throughput. Recursion must therefore stop at large blocks where $O(n^3)$ leaf GEMMs dominate scalar instruction count.
  \item \textbf{Block-level $O(n^2)$ memory traffic vs.\ high ridge points:} Even when recursing only once or twice above large blocks, forming quadrant sums and reassembling outputs adds $O(n^2)$ DRAM/cache reads and writes. On GPUs exceeding $100$~FLOPs/byte, those memory passes cost more than the saved FLOPs unless fused into the GEMM kernel~\cite{subcuber2025}.
  \item \textbf{Weight memory blow-up from precomputation:} Precomputing
    Winograd's weight combinations offline avoids runtime weight-sum passes, but
    expands model RAM by $1.75\times$ when precomputed for a single level of
    Strassen recursion ($k=1$) and $3.06\times$ at $k=2$---unacceptable when unified memory capacity determines which LLMs fit on device.
  \item \textbf{Low-precision rounding and \bos{} outlier contamination:} At 16-bit precision (where FP16 values above $2{,}048$ are spaced by $\ge 2$), SW's input sums mix rows across halves of the prompt, allowing large beginning-of-sequence (\bos{}) sink activations~\cite{xiao2024streamingllm,sun2024massive} to corrupt partner tokens' representations.
\end{enumerate}

\subsection{\dropks{}}
\label{sec:thispaper}

\dropks{} (with drop-in \mlxlm{} layers \kslinear{} and \ksqlinear{}) overcomes
these obstacles on \mOne{}--\mFour{} GPUs:
\begin{enumerate}
\item It applies only $k \in \{1, 2\}$ SW splits above large ($m_\ell \ge 768$) vendor GEMM leaves;
\item It exploits M1--M4's low $23\text{--}28$~FLOPs/byte ridge point while
  reading three of four quadrants in place and folding six of seven output
  additions into \steel{}'s \texttt{addmm} accumulate epilogue (plus optional
  \texttt{SwiGLU}/\texttt{RMSNorm} input fusions);
\item It avoids requiring additional permanent weight memory by computing weight
sums---and 4-bit/8-bit group dequantization---on the fly in smaller transient
scratch buffers; and
\item It preserves accuracy by capping BF16 to a single level of
  recursion ($k=1$) and peeling the
  \bos{} row and odd-length tail rows into a single tile-aligned cubic strip.
  \end{enumerate}

\paragraph{When does \dropks{} help?}
For LLMs, \dropks{} accelerates prefill on dense (and coarse-MoE) models when processing long prompts or multi-prompt batches.
Single-token decode, short chat turns, cached prefixes, and fine-grained sparse MoE experts fall back to native kernels (\cref{sec:guide}).

This paper makes four contributions:
\begin{itemize}
\item \textbf{Roofline crossover model (\cref{sec:analysis}):}
  We derive the traffic-weighted harmonic-mean crossover criterion $H(M,K,N) >
  26bR$ for unfused SW wrappers, validate it empirically across \mOne{} and
  \mFour{}, and use it to predict why M5 and later GPUs with per-core Neural Accelerators ($R \approx 100$) push the unfused crossover to $N^* \approx 7{,}000\text{--}8{,}000$, motivating future tile-loader fusion.
\item \textbf{In-place GPU wrapper and hoisted dequantization (\cref{sec:design}):}
  We design an in-place SW GPU operator (alongside a 60-line Python \texttt{pureMLX} variant) and show that hoisting Q4/Q8 weight dequantization out of \mlx{}'s per-tile \texttt{QMM} loop is both an independently adoptable $1.04\text{--}1.12\times$ prefill optimization and a natural fit for fused Winograd weight unpacking (\texttt{dequant\_fused\_WT}).
\item \textbf{Outlier stability via \bos{} peeling (\cref{sec:integration,sec:accuracy-eval}):}
  We characterize forward and reverse \bos{} sink contamination in
  \llamathree{}~\cite{grattafiori2024llama3} and
  \qwentwentyseven{}~\cite{yang2025qwen3}, showing that peeling row~0 on
  \texttt{down\_proj} eliminates $20\times$
  partner-token KL spikes at $k=1$ and prevents both partner top-1 flips and
  reverse-contamination perplexity doubling in $k=2$ BF16 stress tests,
  while slowing TTFT by less than 0.6\%.
\item \textbf{Cross-generation evaluation and practitioner guide (\cref{sec:eval,sec:guide}):}
  We evaluate the speedup from SW and dequantization hoisting and avoiding
  platform-specific performance cliffs across MPS, \mpsgraph{}, and \mlx{}
  \steel{} on \mOne{} and \mFour{}, measure end-to-end TTFT on two popular
  dense models, and provide guidance for adopters for when to dispatch to SW (\cref{tab:dispatch}).
\end{itemize}

\section{Roofline Analysis: When to Strassen}
\label{sec:analysis}

\begin{table}[t]
\centering
\scriptsize
\setlength{\tabcolsep}{4pt}
\begin{tabular}{@{}cl@{}}
\toprule
Symbol & Meaning \\
\midrule
$M, K, N$ & Matrix dimensions for $C_{M\times N} = A_{M\times K} B_{K\times N}$ \\
$S, n_p$ & Prompt length ($S$) and batch count ($n_p$, prompts or matrices) \\
$b$ & Element size in bytes ($b=2$ for FP16/BF16, $b=4$ for FP32) \\
$k$ & SW recursion depth ($k=0$ is native cubic) \\
$m_\ell$ & Leaf row dimension after $k$ splits ($m_\ell = M_{\text{main}} / 2^k$) \\
$F, B_{\text{mem}}$ & Sustained GEMM compute (FLOP/s) and memory bandwidth (B/s) \\
$R$ & Hardware roofline ridge point, $R = F / B_{\text{mem}}$ (FLOPs/byte) \\
$H(M,K,N)$ & Traffic-weighted harmonic mean of $\langle M,K,N \rangle$ \\
$u$ & Floating-point unit roundoff ($2^{-11}$ FP16, $2^{-8}$ BF16, $2^{-24}$ FP32) \\
\bottomrule
\end{tabular}
\caption{Notation used throughout the analysis and evaluation.}
\label{tab:notation}
\end{table}

In this section, we derive when an unfused SW wrapper beats a native cubic GEMM.\footnote{\Cref{app:why2x2} explains why we use $2\times 2$ SW rather than Karstadt--Schwartz or asymptotically faster schemes.}
\Cref{tab:notation} summarizes the notation used in this section.

\subsection{Crossover Model for Unfused SW}
Consider a single recursion step on an $\langle M, K, N \rangle$ matrix multiply.
A standard cubic GEMM performs $2MKN$ FLOPs.
One $2 \times 2$ SW step replaces it with 7 half-sized GEMMs costing
$$7 \cdot 2(M/2)(K/2)(N/2) = \frac{7}{4}MKN$$
FLOPs, a savings of $\frac{1}{4}MKN$ FLOPs.
On a GPU sustaining $F$~FLOP/s on GEMM, this reduces compute time by $\Delta t_{\text{comp}} = \frac{MKN}{4F}$ seconds.
(Note that this immediately shows that we have a maximum asymptotic speedup of $8/7 \approx 1.14\times$ at $k=1$ and $64/49 \approx 1.3\times$ at $k=2$).

The tradeoff is the additional memory traffic required to form the input combinations and assemble the output.
Three quadrants of $A$ ($A_{00}, A_{01}, A_{11}$) and three of $B$ ($B_{00},
B_{10}, B_{11}$) can be read directly in place without copying.
Forming the four required linear combinations of $A$'s quadrants in a single fused pass therefore reads $A$ once ($MK$ elements) and writes four quarter-sized blocks ($MK$ elements total), moving $2bMK$ bytes; forming the four combinations of $B$ similarly moves $2bKN$ bytes.

On the output side, we can fuse 6 of the 7 output additions into the GEMM
epilogue in \mlx{} (but only five in MPS, which operates in-place).
To create the final output we must then read 
six quarter-matrices ($1.5MN$ elements) and write $MN$ elements into $C$, adding
$2.5bMN$ bytes of standalone output traffic.

In total, one recursion step adds $\Delta B \approx b\,(2MK + 2KN + 2.5MN)$ bytes of standalone memory traffic.

If those extra passes run at sustained memory bandwidth $B_{\text{mem}}$, with
hardware ridge point $R = F / B_{\text{mem}}$~\cite{williams2009roofline}, the
wrapper comes out ahead when the compute time saved exceeds the added memory transfer time ($\Delta
t_{\text{comp}} > \Delta B / B_{\text{mem}}$):
\begin{equation}
  \frac{MKN}{4F} > \frac{b\,(2MK + 2KN + 2.5MN)}{B_{\text{mem}}}.
  \label{eq:ridge}
\end{equation}
Defining the traffic-weighted harmonic mean of the matrix dimensions as
\[
  H(M, K, N) = 6.5\,\Bigl(\frac{2}{N} + \frac{2}{M} + \frac{2.5}{K}\Bigr)^{-1},
\]
the wrapper reduces runtime whenever
\[
  H(M, K, N) > 26\,b\,R.
\]
For a square $N \times N$ matrix multiply, $H(N,N,N) = N$, so the break-even dimension is simply $N^* = 26\,b\,R$.

\begin{table}[t]
\centering
\scriptsize
\caption{Roofline ridge points and idealized unfused $k=1$ square crossover $N^* = 26bR$ from \cref{eq:ridge} (lower $N^*$ means earlier crossover). Sustained $F$ is measured on \mOne{}/\mFour{}; other rows list dense datasheet peaks (using $\sim 75\text{--}85\%$ sustained cuBLAS throughput on NVIDIA FP16 TC lowers $R$ to $\sim 120\text{--}240$ and $N^*$ to $\sim 6{,}200\text{--}12{,}500$, leaving the regime gap unchanged).}
\label{tab:roofline}
\setlength{\tabcolsep}{2.8pt}
\resizebox{\columnwidth}{!}{%
\begin{tabular}{@{}lcccc@{}}
\toprule
Hardware / Precision & GEMM $F$ & BW $B_{\text{mem}}$ & Ridge $R$ & Unfused $N^*$ \\
\midrule
Apple \mOne{} GPU (FP16, 32~GB) & $4.7$~TF & $200$~GB/s & $23$ & $\sim 1{,}200$ \\
Apple \mFour{} GPU (FP16/BF16, 64~GB) & $7.7$~TF & $273$~GB/s & $28$ & $\sim 1{,}500$ \\
NVIDIA A100/H100 (FP32 non-TC) & $19.5/67$~TF & $2.0/3.35$~TB/s & $10\text{--}20$ & $1{,}000\text{--}2{,}100$ \\
NVIDIA RTX 5070 (FP16 TC, 12~GB) & $61.7$~TF & $672$~GB/s & $92$ & $\sim 4{,}800$ \\
Apple M5 Pro GPU (FP16/BF16 NA$^*$) & $\sim 30\text{--}35$~TF & $307$~GB/s & $98\text{--}114$ & $5{,}100\text{--}5{,}900$ \\
NVIDIA A100/H100 (FP16/BF16 TC) & $312/989$~TF & $2.0/3.35$~TB/s & $156\text{--}295$ & $8{,}100\text{--}15{,}300$ \\
NVIDIA H100/B200 (FP8/FP4 TC$^\dagger$) & $2\text{--}9$~PF & $3.35\text{--}8$~TB/s & $600\text{--}1{,}100$ & $20{,}000\text{--}33{,}000^\dagger$ \\
\bottomrule
\end{tabular}}\\[2pt]
\parbox{\columnwidth}{\scriptsize $^*$Analytic prediction for M5 Pro GPU Neural Accelerators~\cite{apple2026m5pro} ($>4\times$ peak GPU AI compute over \mFour{}'s $\sim 8.5$~TF peak, $307$~GB/s unified memory). $^\dagger$Assumes FP16 output accumulation ($b=2$ on $2.5MN$); note also that narrow FP8/FP4 operands cannot form exact $\{0,\pm 1\}$ SW input sums without overflow or precision loss unless first dequantized to 16-bit or dynamically rescaled.}
\end{table}

As \cref{tab:roofline} shows, the $26\,b\,R$ threshold in \cref{eq:ridge}
explains why unfused SW wrappers perform poorly on modern Tensor Cores yet
succeed on low-ridge paths. On an NVIDIA A100, SubCuber's benchmarks show that
the unfused Lai et al.~\cite{lai2013strassen} wrapper beats CUTLASS above $N
\approx 1{,}536$ on non-Tensor-Core FP32 ($R \approx 10$, matching $N^* \approx
1{,}000\text{--}2{,}100$), whereas FP16 Tensor Cores ($R = 156\text{--}295$,
$N^* > 8{,}100\text{--}15{,}300$ unfused) required SubCuber's custom fused CUDA
compiler to cross over around $N = 4{,}096\text{--}5{,}120$~\cite{subcuber2025}.

\mOne{} and \mFour{} GPUs operate at $R \approx 23\text{--}28$~FLOPs/byte in FP16/BF16:
\cref{eq:ridge} predicts an idealized crossover of $N^* \approx
1{,}200\text{--}1{,}500$.
We will see in \cref{sec:eval} that
our formula assumes that some reads in the MLX \texttt{addmm}
are shadowed by compute. This does not fully hold in practice; between that
and the fact that the smaller leaf matrix multiplies execute somewhat
less efficiently, the empirical crossover point is about 1.4--1.75x higher than
suggested by our formula.
Actual single-matrix crossovers occur between a square matrix dimension size of 2000--2500.
On these platforms, a typical 8B LLM prefill shape such as Llama-3's MLP up-projection ($\langle
4096, 4096, 14336 \rangle$, $H = 5{,}250$) exceeds $1.4 \cdot 26bR$ by roughly $2.6\text{--}3.1 \times$.

An unfused wrapper atop Apple's existing GEMM routines should outperform cubic
multiplication on M1--M4 GPUs when $H(M,K,N) \gtrsim 1.4 \cdot 26bR$.
By the same model, we expect the unfused wrapper not to benefit M5 series GPUs,
which have per-core Neural Accelerators (akin to tensor cores) that raise $R$ to
$100$~FLOPs/byte~\cite{apple2026m5pro}. Here, the unfused wrapper's square crossover shifts to $\sim 7{,}000\text{--}8{,}000$, so retaining gains at typical $2\text{K}\text{--}4\text{K}$ prompt chunks will require fusing Winograd's quadrant additions directly into \steel{}'s tile loader.

\subsection{Strassen Accuracy Loss At Low Precision}

An unfortunate consequence of Strassen-family algorithms is that they
suffer floating-point accuracy loss at low precision.

Consider multiplying $A$ by the identity matrix $B$ in IEEE FP16 (10~mantissa
bits, round-to-nearest-even), where representable values between $2{,}048$ and
$4{,}096$ are spaced by exactly $2$:
\[
  A = \begin{bmatrix} 2048 & 1 \\ 1 & 1 \end{bmatrix}, \quad
  B = \begin{bmatrix} 1 & 0 \\ 0 & 1 \end{bmatrix}, \quad
  C_{\text{cubic}} = \begin{bmatrix} 2048 & 1 \\ 1 & 1 \end{bmatrix}.
\]
Standard cubic multiplication evaluates each row of $A$ independently (e.g.,
$C_{11} = 1\cdot 0 + 1\cdot 1 = 1$) and returns the exact matrix $C_{\text{cubic}}$.

Illustrating with classic $2\times 2$ Strassen for brevity, the algorithm
first computes seven intermediate scalar products:
{\small
\begin{align*}
  P_1 &= (A_{00}+A_{11})(B_{00}+B_{11}) = \color{red}\mathbf{(2048+1)\cdot 2 = 4096}, \\
  P_2 &= (A_{10}+A_{11})B_{00} = 2, \quad\; P_3 = A_{00}(B_{01}-B_{11}) = -2048, \\
  P_4 &= A_{11}(B_{10}-B_{00}) = -1, \;\; P_5 = (A_{00}+A_{01})B_{11} = \color{red}\mathbf{2048}, \\
  P_6 &= (A_{10}-A_{00})(B_{00}+B_{01}) = {-2047}, \\
  P_7 &= (A_{01}-A_{11})(B_{10}+B_{11}) = 0,
\end{align*}}%
which recombine (summing left-to-right in FP16) into:
{\small
\[
  \setlength{\arraycolsep}{3pt}
  C_{\text{Str}} =
  \begin{bmatrix}
    P_1 + P_4 - P_5 + P_7 & P_3 + P_5 \\
    P_2 + P_4 & P_1 - P_2 + P_3 + P_6
  \end{bmatrix}
  = \begin{bmatrix} 2048 & \color{red}\mathbf{0} \\ 1 & \color{red}\mathbf{-1} \end{bmatrix}.
\]}

When Strassen adds 2048 to one of the 1 values,
they sum to 2048 instead of 2049 due to the limited precision
of FP16, and this error then affects both a value in the same
row and in the second row; floating point errors in cubic GEMM, in
contrast, only affect the values in output cells to which they \emph{should}
contribute in the dot product
~\cite{higham2002accuracy,ballard2016stability}. In Strassen-style
algorithms,
a single large row or column entry can perturb unrelated outputs.
Winograd's four-term combination $S_4 = A_{01} - A_{10} - A_{11} + A_{00}$ also
increases worst-case input magnitude by up to $4\times$ at $k=1$ and $16\times$
at $k=2$.

In~\cref{sec:integration}, we show how to mitigate part of this problem by
peeling specific rows that are known to contain large values during LLM prefill.
Even without large outliers, however, each SW recursion step compounds baseline
rounding error as $O(u \cdot c^k)$ with unit roundoff
$u$~\cite{higham2002accuracy}. On \mFour{} \mlx{} \steel{} (which accumulates
16-bit GEMM tiles in FP32), relative Frobenius error against an FP32 reference on
well-scaled $4{,}096^2\text{--}8{,}192^2$ $\mathcal{N}(0,1)$ matrices rises from
$0.036\%$ for native cubic FP16 to $0.097\%$ at $k=1$ and $0.26\%$ at $k=2$.
Cubic BF16 starts with higher error still ($0.29\%$), and its errors become
rapidly worse: $0.78\%$ at $k=1$ and
$2.09\%$ at $k=2$. We
therefore cap pure BF16 at $k=1$ throughout this paper.

\section{\dropks{} Design}
\label{sec:design}

\dropks{} captures SW's FLOP reduction without extra permanent weight memory,
changes to Apple's GEMM kernels, or overhead on small or single-token decode
calls. The process it performs is multiplying an input matrix $A$ by a weight
matrix $W \in \mathbb{R}^{N \times K}$ to compute $C = A W^\top$.

\subsection{Dense GPU Operator and Walkthrough}
\label{sec:gpu-design}

\begin{algorithm}[t]
\caption{\dropks{} GPU Operator (\texttt{sw\_linear\_matmul}). \textsc{Leaf}$(L,R)$ computes $LR$; \textsc{LeafAdd}$(\text{acc},L,R,\alpha)$ computes $\text{acc} + \alpha LR$ via \texttt{mx.addmm} (or recursively at $k=2$); \textsc{PackCStitch} writes quadrants $C_{00}, C_{01}, C_{10}, C_{11}$ together with head ($0{:}h_0$) and tail ($t_0{:}M$) rows from $C_{\text{ht}}$.}
\label{alg:dropks}
\scriptsize
\begin{algorithmic}[1]
\Require $A \in \mathbb{R}^{M \times K}$, $W \in \mathbb{R}^{N \times K}$ (\texttt{NT} layout), depth $k \in \{1, 2\}$, head peel $h_0$
\If{$M < 1536$ \textbf{or} $\min(K, N) < 2048$} \Return $\text{GEMM}(A, W^\top)$ \EndIf
\State $\text{align} \gets 64 \cdot 2^k$;\; $M_{\text{main}} \gets \lfloor (M - h_0) / \text{align} \rfloor \cdot \text{align}$;\; $t_0 \gets h_0 + M_{\text{main}}$
\If{$h_0 > 0$ \textbf{or} $t_0 < M$}
  \State $A_{\text{ht}} \gets \text{Concat}(A[0{:}h_0], A[t_0{:}M])$;\; $C_{\text{ht}} \gets \text{GEMM}(A_{\text{ht}}, W^\top)$ \Comment{Reads $W$ once}
\EndIf
\State $(S_1, S_2, S_3, S_4) \gets \textsc{FusedA}(A, \text{row\_off}{=}h_0, M_{\text{main}}, K)$ \Comment{128-bit, 1 read}
\State $(T_1, T_2, T_3, T_4) \gets \textsc{FusedWT}(W, N, K)$ \Comment{Scratch buffer}
\State $P_1 \gets \textsc{Leaf}(A_{00}, W_{00}^\top)$;\quad $C_{00} \gets \textsc{LeafAdd}(P_1, A_{01}, W_{01}^\top, +1)$
\State $U_2 \gets \textsc{LeafAdd}(P_1, S_2, T_2^\top, +1)$;\quad $U_3 \gets \textsc{LeafAdd}(U_2, S_3, T_3^\top, +1)$
\State $C_{10} \gets \textsc{LeafAdd}(U_3, A_{11}, T_4^\top, -1)$
\State $U_{25} \gets \textsc{LeafAdd}(U_2, S_1, T_1^\top, +1)$ \Comment{$U_2 + P_5$ via \texttt{addmm}}
\State $C_{01} \gets \textsc{LeafAdd}(U_{25}, S_4, W_{11}^\top, +1)$
\State \Return $\textsc{PackCStitch}(C_{00}, C_{01}, C_{10}, U_3, U_{25}, U_2, C_{\text{ht}}, h_0, t_0)$
\end{algorithmic}
\end{algorithm}

\Cref{alg:dropks} shows the GPU operator behind \kslinear{} on \mlx{} \steel{}.
We illustrate the algorithm using \llamathree{}'s MLP down-projection
(\texttt{down\_proj}) at $S=4{,}096$, an $\langle M=4{,}096, K=14{,}336,
N=4{,}096 \rangle$ multiply.

First, line 1 checks if the matrix's dimensions qualify for SW; if not, it
immediately invokes standard GEMM. Here, the 4096 tokens create a large
enough batch to be worthwhile.

Before calling this operator, $h_0 == 1$ rows containing beginning-of-sequence tokens
have been peeled.
As a result, the formerly power-of-two size becomes
4095 tokens. Line 2 calculates how many of these rows we can throw directly into
a GEMM while satisfying the 64-element alignment requirements of MLX's
matmul (doing otherwise drops performance precipitously). Note that because
we recurse, we need to ensure a multiple of $2^k \cdot 64$, not just 64.
$M_{\text{main}}$ stores that size, and we peel the remaining 255 rows.
On line 4, we combine the peeled head row with the peeled tail into a
single smaller GEMM call; at line 12, we will stitch together these results
with the main matrix multiply results.

For this matrix, the remaining size can handle $k=2$ recursive steps
before the harmonic mean $H(M, K, N)$ drops below threshold.
Lines~5--12 execute SW on rows $1\dots 3{,}840$.
\textsc{FusedA} reads $A$ once and writes Winograd's four input combinations, while \textsc{FusedWT} does the same on row-major $W \in \mathbb{R}^{N \times K}$ (with $B = W^\top$, so $B_{01} = W_{10}^\top$ and $B_{10} = W_{01}^\top$):
{\small
\begin{align*}
  S_1 &= A_{10} + A_{11}, \; S_2 = S_1 - A_{00}, \; S_3 = A_{00} - A_{10}, \; S_4 = A_{01} - S_2, \\
  T_1 &= W_{10} - W_{00}, \; T_2 = W_{11} - T_1, \; T_3 = W_{11} - W_{10}, \; T_4 = T_2 - W_{01}.
\end{align*}}%
The three unmodified quadrants of $A$ ($A_{00}, A_{01}, A_{11}$) and $W$ ($W_{00}, W_{01}, W_{11}$) are read in place via 2D strided offsets.
Line~10 evaluates the fifth Winograd product $P_5 = S_1 T_1^\top$ directly into $U_{25} = U_2 + P_5$ via out-of-place \texttt{mx.addmm}, folding a sixth output addition into \steel{}'s GEMM epilogue (saving one standalone addition pass at $k=1$ and eight at $k=2$).
Finally, \textsc{PackCStitch} (line~12) writes all four output quadrants and
peeled rows $C_{\text{ht}}$ in one coalesced pass.
Importantly for accuracy, many of the internal computations in
\textsc{PackCStitch} and the system GEMM happen in FP32 registers, so the
accuracy loss due to Strassen is somewhat lower than might otherwise be predicted.

\subsection{Hoisted and Fused Q4/Q8 Weight Dequantization}
\label{sec:quant-design}
For group-quantized models (group size $32$ or $64$), \mlx{}'s 
\texttt{quantized\_matmul} (\texttt{QMM}) unpacks nibbles or bytes and applies
per-group scales inside every matrix multiply-accumulate (MMA) tile loop.
During prefill, where execution is compute-bound rather than
weight-bandwidth-bound, this repeated per-tile unpacking limits sustained
throughput (\cref{sec:ttft-eval}).
A useful observation is that simply calling \texttt{mx.dequantize} once per
layer call and multiplying via dense cubic \steel{} (\texttt{Deq+Steel}) already
speeds up prefill by $1.04\text{--}1.12\times$, an optimization an \mlxlm{} user can adopt without SW.

\ksqlinear{} goes one step further by fusing that dequantization pass with \textsc{FusedWT}: a single
\texttt{dequant\_fused\_WT} Metal kernel reads the packed 4-bit or 8-bit
weights, scales, and biases once ($0.25\text{--}0.5\times$ FP16 read traffic),
dequantizes and forms $(T_1, T_2, T_3, T_4)$ in FP32 registers, and writes the
seven required $(N/2) \times (K/2)$ blocks $(T_2, T_3, T_4, T_1, W_{00}, W_{01},
W_{11})$---skipping the unused $W_{10}$ quadrant---into transient scratch memory.
All $7^k$ leaf GEMMs then run at full dense \steel{} speed without storing
dequantized weights permanently in RAM, while peeled remainder rows ($A_{\text{ht}}$)
call native \texttt{QMM} directly.
Appendix~\ref{app:gpu} describes additional GPU scheduling details and workarounds
for platform library quirks.

\section{Integration into \mlxlm{} and Outlier Stability}
\label{sec:integration}

\subsection{LLM Serving Integration}
Enabling \dropks{} in \mlxlm{} requires patching a loaded model's linear layers in place and setting a $4{,}096$-token prefill step size\footnote{Included as the standalone \texttt{dropsw} Python package in our source release (\texttt{pip install ./dropsw}).}:
\begin{lstlisting}
import dropsw, mlx_lm
m, tok = mlx_lm.load(
    "mlx-community/Meta-Llama-3.1-8B-Instruct-4bit")
dropsw.patch_model(m)  # wraps Linear & QuantizedLinear
out = mlx_lm.generate(m, tok, prompt=p, prefill_step_size=4096)
\end{lstlisting}

\paragraph{Prefill chunk-size configuration.}
Many local serving frontends split long prompts into smaller microbatches by
default ($512$ tokens in \texttt{llama.cpp}'s \texttt{-ub} flag and older
\mlxlm{}/LM-Studio configs, or $2{,}048$ tokens in \mlxlm{}'s
\texttt{prefill\_step\_size}).
Raising the prefill step size to 4096 or 8192 enables SW at $k=2$ and
enables input fusion (which requires at least 4096).

Transformer blocks also enable two cross-layer optimizations:
\begin{itemize}
  \item \textbf{Sharing transformed inputs across sibling projections:} In
    SwiGLU MLPs (\texttt{gate\_proj} and \texttt{up\_proj})---and across
    separate Q/K/V projections on full multi-head attention models where $N_k,
    N_v \ge 2{,}048$---sibling layers multiply the same activations $A$ by different
    weights. Computing \textsc{FusedA} once and sharing $(S_1\dots S_4)$ avoids
    redundant reads without concatenating heterogeneous weights such as
    $[W_q; W_k; W_v]$, which would increase cross-row FP contamination.
  \item \textbf{Fusing preceding elementwise ops:} For $M \ge 4{,}096$, folding \texttt{RMSNorm} or \texttt{SwiGLU} directly into \textsc{FusedA} eliminates intermediate activation reads/writes and evaluates Winograd's input sums in FP32 registers before 16-bit rounding.
\end{itemize}

\subsection{Handling \bos{} Activation Outliers}

\begin{table}[t]
\centering
\scriptsize
\caption{Per-row max-abs activation profile ($\ell_\infty$ row norm $m_r = \max_c |A_{r,c}|$) across all 32 layers of \llamathree{} on a \bos{}-prefixed WikiText-2 prompt ($S=2{,}048$). \texttt{Max / Med} divides $\max_r m_r$ (achieved at an interior token on \texttt{q/k/v} and \texttt{o\_proj}, and at row~0 on \texttt{gate/up} and \texttt{down\_proj}) by $\mathrm{median}_r m_r$.}
\label{tab:bos_profile}
\setlength{\tabcolsep}{3.5pt}
\begin{tabular}{@{}lccccc@{}}
\toprule
Projection Input & Prev.\ Op & Worst Layer & Row 0 & Median & Max / Med \\
\midrule
\texttt{q/k/v\_proj} & \texttt{RMSNorm} & L00 & $6.47$ & $2.62$ & $2.6\times$ \\
\texttt{o\_proj} & \texttt{SDPA} & L24 & $0.31$ & $0.80$ & $4.9\times$ \\
\texttt{gate/up\_proj} & \texttt{RMSNorm} & L31 & $14.06$ & $1.84$ & $7.6\times$ \\
\textbf{\texttt{down\_proj}} & \textbf{\texttt{SwiGLU}} & \textbf{L01} & \textbf{478.00} & \textbf{0.24} & \textbf{1,965.8$\times$} \\
\bottomrule
\end{tabular}
\end{table}

Profiling projection inputs across all 32 layers of \llamathree{}
(\cref{tab:bos_profile}) shows why real LLM activations behave differently from
synthetic Gaussian test matrices. Because \texttt{RMSNorm} normalizes each token
row before \texttt{q/k/v\_proj} and \texttt{gate/up\_proj}, their row magnitudes
stay within $2.6\text{--}7.6\times$ of the median row. Right after the
\texttt{SwiGLU} gate in Layer~1's \texttt{down\_proj}, however, row~0 (\bos{})
reaches $478.00$ vs.\ a median row magnitude of $0.24$---a nearly $2{,}000\times$
attention-sink outlier~\cite{xiao2024streamingllm,sun2024massive}.

Running Strassen across this outlier causes two distinct problems depending on
whether rows are rescaled (\cref{sec:accuracy-eval} quantifies both in
\cref{tab:ppl}):
\begin{enumerate}
  \item \textbf{Forward contamination:} As in the $2\times 2$ example in
    \cref{sec:analysis}, unmodified Strassen adds row~0 ($478.00$) to its
    partner row $M/2$ ($0.24$), swamping the partner token's low-order mantissa
    bits and corrupting its output logits.
  \item \textbf{Reverse contamination under row rescaling:} A standard numerical
    linear algebra fix for Strassen outliers is diagonal equilibration---normalizing
    each row's magnitude before Strassen~\cite{ballard2016stability} (even using exact
    power-of-two scale factors so scaling itself introduces no rounding error)
    and undoing the scale at the output. While this fixes partner row~$M/2$, in
    7-bit BF16 at $k=2$ it unexpectedly \emph{doubles} overall corpus perplexity
    degradation. Scaling
    row~0 down by $512\times$ brings it to unit magnitude, allowing ordinary
    rounding noise from partner rows to perturb the scaled \bos{} vector;
    multiplying row~0 back by $512\times$ at the output magnifies that noise,
    and later attention layers---which attend heavily to the \bos{}
    sink---broadcast the corrupted \bos{} representation to every subsequent
    token.
\end{enumerate}

Taking an application-specific approach by peeling row~0 into the cubic remainder strip ($A_{\text{ht}}$ in
\cref{alg:dropks}) avoids both failure modes: \bos{} is multiplied at native
precision without touching other rows, and rows $1\dots S-1$ enter Strassen free
of the outlier ($\max |A[1{:}]| \le 85.5$, well below FP16's $65{,}504$ overflow ceiling), adding less than $0.6\%$ to TTFT.
Persistent \emph{column} (channel) outliers~\cite{dettmers2022llmint8} mixed across $j$ and $j+K/2$ are likewise benign once row~0 is peeled: unlike a row outlier, a large column already scales every token's true dot product.

\paragraph{Prefix caching, multi-prompt batching, and non-row-0 sinks.}
Real serving workloads introduce three cases where attention-sink or
massive-activation rows~\cite{sun2024massive} do not sit solely at row~0:
(1)~When KV-cache prefix reuse is active (or on chunks $2\dots C$ of chunked
prefill, where \texttt{cache.offset > 0}), row~0 of the new chunk is not
sequence position~0, so \dropks{} skips head peeling and avoids rounding
power-of-two chunks down to $M_{\text{main}}$.
(2)~In equal-length power-of-two multi-prompt batches such as
$n_p = 4 \times 2{,}048$ (\cref{sec:ttft-eval}), the four \bos{} rows
$\{0, 2048, 4096, 6144\}$ pair exclusively with \emph{each other} across
$k \le 2$ splits without contaminating interior tokens.
(3)~In variable-length continuous batching---or in architectures without an
explicit \bos{} token where massive activations form on position~0 or early
delimiter tokens~\cite{sun2024massive}---outliers can appear at arbitrary row
indices. Because \textsc{PackCStitch} gathers an arbitrary index list into
$A_{\text{ht}}$, peeling generalizes directly either to all sequence-start
offsets supplied by the batch scheduler or to any row exceeding a magnitude
threshold (e.g., $>32\times$ median) identified by a single-pass SIMD
\texttt{row\_absmax} scan taking roughly 0.4~ms.

\paragraph{Cross-request coupling and batch invariance.}
The fact that SW couples two unrelated rows $r$ and $r + M/2$ has
negligible effect on interactive local serving (\cref{sec:accuracy-eval}), but it
could break per-request determinism and batch invariance for datacenter serving
when multiple users' requests are batched together. Serving stacks that require
per-request determinism would need to invoke \dropks{} independently per request
and would not be able to leverage its speedup for batch prefill or large-batch decode.

\section{Experimental Evaluation}
\label{sec:eval}

We first evaluate \dropks{} end-to-end in \mlxlm{} on dense and quantized 8B
and 27B language models, measuring prefill speedups (\cref{sec:ttft-eval}) and
numerical accuracy (\cref{sec:accuracy-eval}). We then examine standalone GPU
GEMM microbenchmarks across all three Apple Silicon GPU linear algebra
backends (\cref{sec:gpu-eval}) to test our roofline crossover model
and isolate kernel-level behavior, and conclude with a profiling and roofline
analysis of fine-grained sparse MoE models (\cref{sec:moe-eval}).

\subsection{Experimental Setup and Metrics}

\begin{table}[t]
\centering
\scriptsize
\setlength{\tabcolsep}{3.5pt}
\begin{tabular}{@{}lll@{}}
\toprule
Specification & \textbf{Apple \mOne{}} & \textbf{Apple \mFour{}} \\
\midrule
Device & 16-in M1 Pro MacBook & Mac mini M4 Pro \\
CPU Cores & 10 (8P + 2E) & 14 (10P + 4E) \\
GPU & 16-core (Apple7) & 20-core (Apple9) \\
Unified Memory & 32~GB ($\sim 200$~GB/s) & 64~GB ($\sim 273$~GB/s) \\
macOS & 26.7.3 & 26.4.1 \\
Software Stack & \multicolumn{2}{l}{\mlx{}~0.32.5, \mlxlm{}~0.32.2, MPS, \mpsgraph{}} \\
\bottomrule
\end{tabular}
\caption{Evaluation hardware and software.}
\label{tab:testbed}
\end{table}

\paragraph{Testbed and measurements.}
\Cref{tab:testbed} lists our two test machines: an \mOne{} laptop and an \mFour{} desktop, both run on AC power in standard macOS Automatic energy mode on otherwise idle systems without thermal throttling across our timing windows.
We run warmup iterations before timing (including GPU clock-state warmup on \mpsgraph{}) and report the mean (2--8 runs for microbenchmarks) or median (3 runs for $S \le 4{,}096$, 2 runs for $S \ge 8{,}192$) wall-clock times; steady-state run-to-run variance is under $1\%$.

\paragraph{Metrics.}
Throughout this section, we report \emph{speedup} as $t_{\text{baseline}} /
t_{\text{method}}$ (values above $1.0\times$ are faster). To separate sub-cubic arithmetic gains from dequantization hoisting and layout cliffs, we report both total speedup over native \mlx{} and \emph{SW-attributable speedup} over the fastest cubic baseline (\texttt{Deq+Steel} or \texttt{NN} \steel{}).
We also report \emph{effective throughput} (eGFLOP/s or eTFLOP/s), defined as the cubic
operation count $2MKN$ divided by wall-clock runtime.

To quantify floating-point rounding error in standalone GEMMs, we report the
\emph{relative Frobenius error} $\|C_{\text{SW}} - C_{\text{ref}}\|_F /
\|C_{\text{ref}}\|_F$ against an FP32 reference.
For end-to-end LLM experiments, we report wall-clock
\emph{time to first token} (TTFT) and prefill throughput (tokens/s)---including
KV-cache allocation and writes as well as first-token \texttt{lm\_head}
evaluation---alongside \emph{WikiText-2 test perplexity}, paired
cluster-bootstrap $95\%$ confidence intervals on the perplexity difference
$\Delta\text{PPL}$, top-1/top-5
next-token agreement, and next-token logit KL divergence across $4{,}096$-token
chunks starting with \bos{} at row~0.

\paragraph{Baselines.}
We compare \dropks{} against the three native Apple GPU linear algebra backends:
\begin{itemize}
  \item \textbf{\mlx{}~0.32.5 \steel{}:} Apple's template library of \texttt{simdgroup\_matrix} GPU kernels (\texttt{mx.matmul} and \texttt{mx.quantized\_matmul}), plus \texttt{Deq+Steel} (\texttt{mx.dequantize} followed by cubic \steel{}) for quantized models.
  \item \textbf{\mps{} (MPS):} Apple's Metal matrix multiplication primitive, evaluated in its faster \texttt{NN} layout for FP32, FP16, and mixed \texttt{F16->F32}.
  \item \textbf{\mpsgraph{} BF16:} Apple's graph compiler, used for native \mFour{} BF16 because \mps{} does not support BF16.
\end{itemize}

\subsection{End-to-End LLM Prefill Speedups}
\label{sec:ttft-eval}
\label{sec:quant-eval}

\begin{figure}[t]
\centering
\begin{tikzpicture}
\begin{axis}[
  ybar,
  bar width=6.2pt,
  width=0.98\columnwidth,
  height=4.3cm,
  ylabel={Prefill Throughput (tok/s)},
  symbolic x coords={S=2048, S=4096, S=8192},
  xtick=data,
  xticklabel style={font=\scriptsize},
  ylabel style={font=\scriptsize},
  yticklabel style={font=\scriptsize},
  ymin=0, ymax=620,
  ymajorgrids=true,
  grid style=dashed,
  legend style={at={(0.5,1.03)}, anchor=south, font=\scriptsize, legend columns=2, draw=none},
  legend image code/.code={\draw[#1, draw=none] (0cm,-0.06cm) rectangle (0.20cm,0.14cm);},
  enlarge x limits=0.23,
]
\addplot[fill=cNative, draw=none] coordinates {(S=2048,463) (S=4096,426) (S=8192,405)};
\addplot[fill=cPure, draw=none]   coordinates {(S=2048,506) (S=4096,488) (S=8192,454)};
\addplot[fill=cBF, draw=none]     coordinates {(S=2048,533) (S=4096,531) (S=8192,503)};
\addplot[fill=cKS, draw=none]     coordinates {(S=2048,536) (S=4096,538) (S=8192,507)};
\legend{Native Q4 (\texttt{QMM}), Native FP16 (\steel{}), \dropks{} Q4, \dropks{} FP16}
\end{axis}
\end{tikzpicture}
\caption{End-to-end \llamathree{} prefill throughput in \mlxlm{} on Apple
  \mFour{} (FP16 activations; median). Native 4-bit quantized prefill
  is slower than native dense FP16 due to per-tile unpacking overhead;
  \dropks{} makes Q4 faster than both native Q4 and native dense FP16 while
  using $2.7\times$ less memory.}
\label{fig:ttft}
\end{figure}
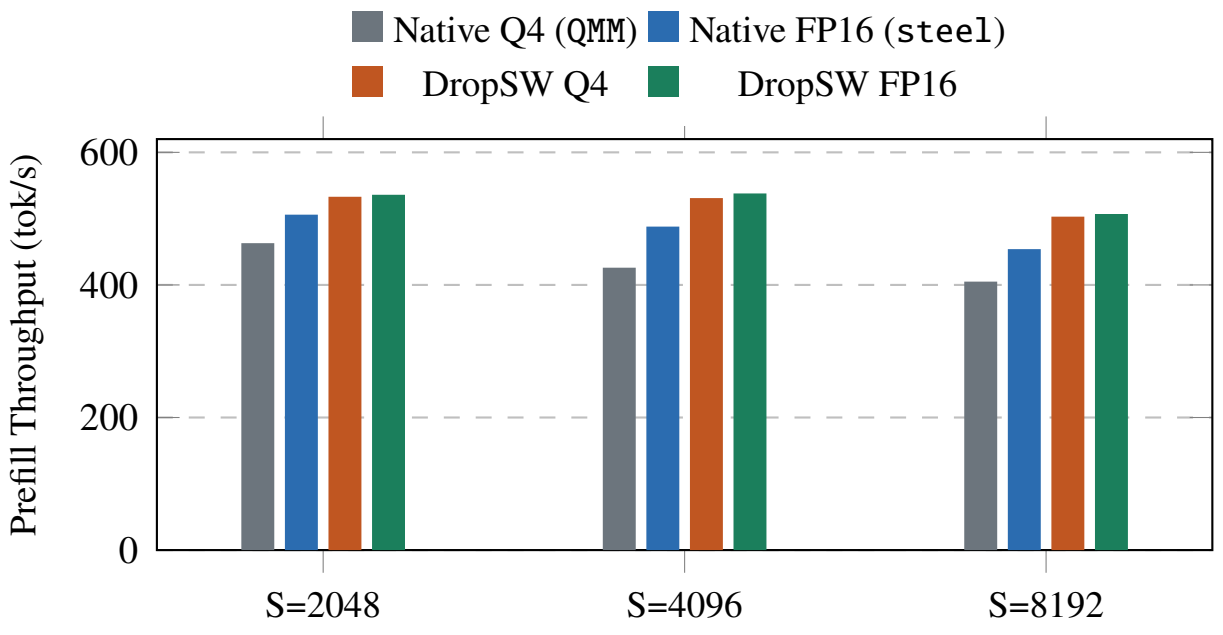

\begin{table}[t]
\centering
\scriptsize
\setlength{\tabcolsep}{2.2pt}
\resizebox{\columnwidth}{!}{%
\begin{tabular}{@{}llccccc@{}}
\toprule
Model & Act., $S$ ($k$) & Native \texttt{QMM} & \texttt{Deq+Steel} & \dropks{} & SW / Deq & Total \\
\midrule
Llama-3 8B Q4 & FP16, $S=1024$ ($k=1$) & 2174~ms & 1.04$\times$ & 1989~ms & 1.05$\times$ & 1.09$\times$ \\
Llama-3 8B Q4 & FP16, $S=2048$ ($k=1$) & 4420~ms & 1.07$\times$ & 3845~ms & 1.07$\times$ & 1.15$\times$ \\
Llama-3 8B Q4 & FP16, $S=4096$ ($k=2$) & 9609~ms & 1.12$\times$ & 7707~ms & 1.12$\times$ & 1.25$\times$ \\
Llama-3 8B Q4 & FP16, $S=8192$ ($k=2$) & 20225~ms & 1.11$\times$ & 16280~ms & 1.12$\times$ & 1.24$\times$ \\
Llama-3 8B Q4 & BF16, $S=4096$ ($k=1$) & 9160~ms & 1.08$\times$ & 7854~ms & 1.08$\times$ & 1.17$\times$ \\
Llama-3 8B Q4 & BF16, $S=8192$ ($k=1$) & 19620~ms & 1.08$\times$ & 16852~ms & 1.08$\times$ & 1.16$\times$ \\
\midrule
Llama-3 8B Q8 & FP16, $S=4096$ ($k=2$) & 9461~ms & 1.11$\times$ & 7724~ms & 1.10$\times$ & 1.22$\times$ \\
Llama-3 8B Q8 & FP16, $S=8192$ ($k=2$) & 20361~ms & 1.11$\times$ & 16287~ms & 1.13$\times$ & 1.25$\times$ \\
Llama-3 8B Q8 & BF16, $S=4096$ ($k=1$) & 9168~ms & 1.08$\times$ & 7867~ms & 1.08$\times$ & 1.17$\times$ \\
Llama-3 8B Q8 & BF16, $S=8192$ ($k=1$) & 19711~ms & 1.08$\times$ & 16850~ms & 1.08$\times$ & 1.17$\times$ \\
\midrule
\qwentwentyseven{} Q4/Q8 & BF16, $S=1024$ ($k=1$) & 7744~ms & 1.06$\times$ & 7055~ms & 1.04$\times$ & 1.10$\times$ \\
\qwentwentyseven{} Q4/Q8 & BF16, $S=2048$ ($k=1$) & 16095~ms & 1.12$\times$ & 13320~ms & 1.08$\times$ & 1.21$\times$ \\
\qwentwentyseven{} Q4/Q8 & BF16, $S=4096$ ($k=1$) & 31540~ms & 1.10$\times$ & 26338~ms & 1.09$\times$ & 1.20$\times$ \\
\bottomrule
\end{tabular}}
\caption{End-to-end quantized prefill TTFT in \mlxlm{} on \mFour{}. \texttt{Deq+Steel} and \texttt{Total} report speedup over \texttt{QMM}; \texttt{SW / Deq} isolates SW's speedup ($t_{\text{Deq+Steel}}/t_{\text{DropSW}}$) over hoisted cubic GEMM.}
\label{tab:quantized}
\end{table}

\begin{table}[t]
\centering
\scriptsize
\setlength{\tabcolsep}{2.3pt}
\resizebox{\columnwidth}{!}{%
\begin{tabular}{@{}lccccc@{}}
\toprule
Config (\mFour{}) & Attn\% & Native ms (GB) & \dropks{} ms (GB) & Speedup & \dropks{} Tok/s \\
\midrule
FP16 $S=2048$ ($k=1$) & $4.4\%$ & 4048~ms (15.7) & 3821~ms (16.0) & 1.06$\times$ & 536 \\
FP16 $S=3003$ (odd) & $6.3\%$ & 6048~ms (16.1) & 5676~ms (16.1) & 1.07$\times$ & 529 \\
FP16 $S=4096$ ($k=2$) & $10.6\%$ & 8386~ms (16.3) & 7617~ms (16.8) & 1.10$\times$ & 538 \\
FP16 $S=8192$ ($k=2$) & $14.6\%$ & 18035~ms (16.9) & 16160~ms (18.0) & 1.12$\times$ & 507 \\
FP16 $n_p{=}4{\times}2048$ & $4.5\%$ & 16083~ms (16.9) & 14203~ms (18.0) & 1.13$\times$ & 577 \\
FP16 $n_p{=}4{\times}2048$ (+Fuse) & $4.5\%$ & 16091~ms (16.9) & 14116~ms (18.3) & 1.14$\times$ & 580 \\
\midrule
BF16 $S=2048$ ($k=1$) & $4.5\%$ & 4049~ms (15.7) & 3828~ms (16.0) & 1.06$\times$ & 535 \\
BF16 $S=3003$ (odd) & $6.3\%$ & 6052~ms (16.1) & 5677~ms (16.1) & 1.07$\times$ & 529 \\
BF16 $S=4096$ ($k=1$) & $8.1\%$ & 8393~ms (16.3) & 7837~ms (16.5) & 1.07$\times$ & 523 \\
BF16 $S=8192$ ($k=1$) & $14.7\%$ & 18059~ms (16.9) & 16778~ms (17.7) & 1.08$\times$ & 488 \\
BF16 $n_p{=}4{\times}2048$ & $4.5\%$ & 16098~ms (16.9) & 14786~ms (17.7) & 1.09$\times$ & 554 \\
\bottomrule
\end{tabular}}
\caption{End-to-end dense 16-bit Llama-3 TTFT and speedup on \mFour{} (higher
  speedup is better); peak allocator RAM in GB in parentheses; \texttt{Attn\%} is
  the fraction of native TTFT attributable to self-attention and KV-cache updates.}
\label{tab:ttft}
\end{table}

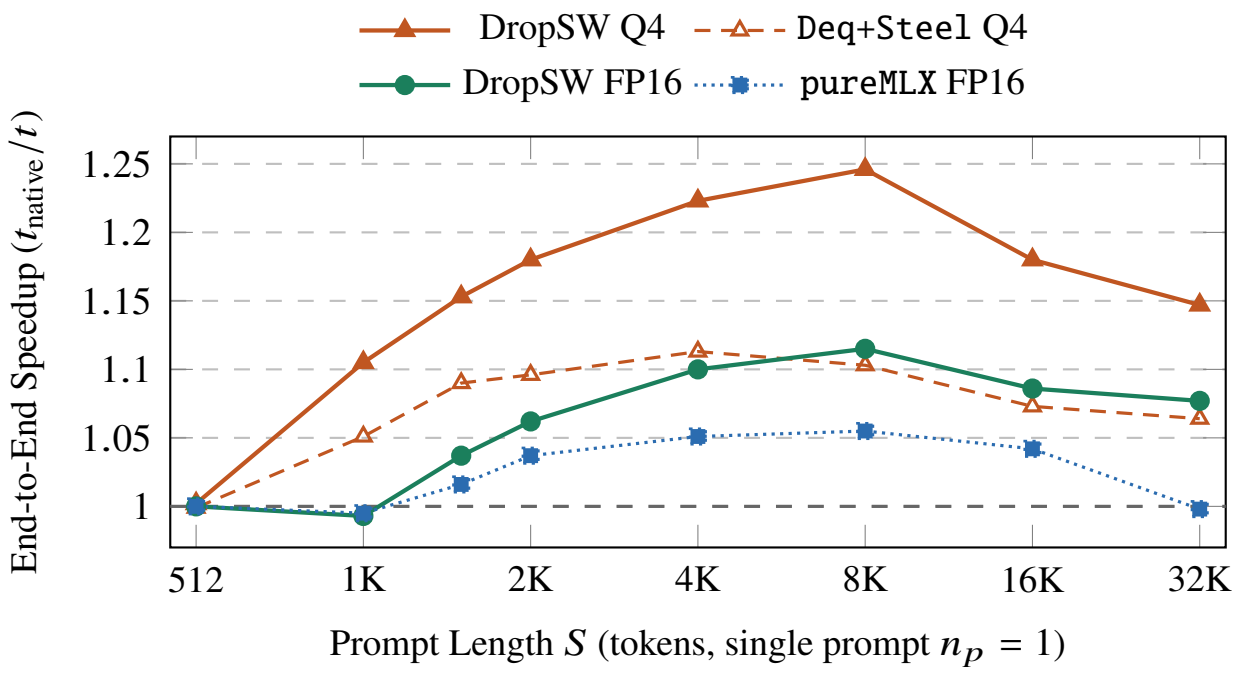
\begin{figure}[t]
\centering
\begin{tikzpicture}
\begin{axis}[
  width=0.98\columnwidth,
  height=4.3cm,
  xmode=log,
  log basis x=2,
  xlabel={Prompt Length $S$ (tokens, single prompt $n_p=1$)},
  ylabel={End-to-End Speedup ($t_{\text{native}}/t$)},
  xtick={512,1024,2048,4096,8192,16384,32768},
  xticklabels={512,1K,2K,4K,8K,16K,32K},
  ytick={1.00,1.05,1.10,1.15,1.20,1.25},
  ymin=0.97, ymax=1.27,
  xmin=460, xmax=36500,
  xlabel style={font=\scriptsize},
  ylabel style={font=\scriptsize},
  xticklabel style={font=\scriptsize},
  yticklabel style={font=\scriptsize},
  ymajorgrids=true,
  grid style=dashed,
  legend style={at={(0.5,1.03)}, anchor=south, font=\scriptsize, legend columns=2, draw=none},
]
\draw[dashed, black!60, semithick] (axis cs:460,1.0) -- (axis cs:36500,1.0);
\addplot[color=cBF, thick, mark=triangle*, mark size=1.7pt]
  coordinates {(512,1.002) (1024,1.105) (1536,1.153) (2048,1.180) (4096,1.223) (8192,1.246) (16384,1.180) (32768,1.147)};
\addplot[color=cBF, semithick, densely dashed, mark=triangle, mark options={solid}, mark size=1.7pt]
  coordinates {(512,0.999) (1024,1.051) (1536,1.090) (2048,1.096) (4096,1.113) (8192,1.103) (16384,1.073) (32768,1.064)};
\addplot[color=cKS, thick, mark=*, mark size=1.5pt]
  coordinates {(512,1.000) (1024,0.993) (1536,1.037) (2048,1.062) (4096,1.100) (8192,1.115) (16384,1.086) (32768,1.077)};
\addplot[color=cPure, semithick, densely dotted, mark=square*, mark size=1.4pt]
  coordinates {(512,1.000) (1024,0.995) (1536,1.016) (2048,1.037) (4096,1.051) (8192,1.055) (16384,1.042) (32768,0.998)};
\legend{\dropks{} Q4, \texttt{Deq+Steel} Q4, \dropks{} FP16, \texttt{pureMLX} FP16}
\end{axis}
\end{tikzpicture}
\caption{End-to-end Llama-3 TTFT speedup vs.\ prompt length $S \in [512,
    32\text{K}]$ on \mFour{} as prompt length grows.}
\label{fig:ttft_curve}
\end{figure}

We patched \llamathree{} (32 layers, $d=4{,}096$, $d_{\text{ff}}=14{,}336$),
which we will refer to as Llama-3, and
\qwentwentyseven{}~\cite{yang2025qwen3}\footnote{\texttt{Youssofal/\allowbreak Qwen3.8-27B-\allowbreak MTPLX-\allowbreak Optimized-\allowbreak Speed}, a mixed Q4 (\texttt{g=32}) / Q8 (\texttt{g=64}) \mlx{} conversion of the 64-layer hybrid Qwen3.5/3.8 27B architecture.} in \mlxlm{} using \kslinear{} and \ksqlinear{}.
Both Native and \dropks{} use identical chunking: a single prefill step (\texttt{prefill\_step\_size} $= S$) for $S \le 8{,}192$, and $4{,}096$-token chunks for $S \ge 16\text{K}$.
Across both models, \dropks{} speeds up end-to-end prefill by
$1.09\text{--}1.25\times$ total on 4-bit and 8-bit quantized weights ($1.04\text{--}1.12\times$ from hoisting dequantization compounded with $1.04\text{--}1.13\times$ from SW; \cref{tab:quantized}) and by $1.06\text{--}1.14\times$ on dense
16-bit weights (\cref{tab:ttft}).

\paragraph{Quantized prefill and separating dequantization from SW.}
4-bit or 8-bit group-quantized models are widely used on macOS to fit larger checkpoints in unified memory.
\Cref{fig:ttft} highlights a counterintuitive
property of native \mlx{} prefill: on \llamathreeshort{} at $S=4{,}096$, native Q4
prefill (\texttt{mx.quantized\_matmul}, $426$~tok/s) is $13\%$ \emph{slower}
than native dense FP16 prefill ($488$~tok/s) because compute-bound prefill pays \texttt{QMM}'s nibble-unpacking and scaling ALU instructions inside every MMA tile loop.

\Cref{tab:quantized} shows that
hoisting dequantization out of \texttt{QMM} (\texttt{Deq+Steel}) speeds \mFour{}
by $1.04\text{--}1.12\times$ with no numerical change.
Applying SW atop that dequantized path via \texttt{dequant\_fused\_WT} adds another $1.05\text{--}1.13\times$ in FP16 and $1.04\text{--}1.09\times$ in $k=1$ BF16 (\texttt{SW / Deq})---matching our dense 16-bit SW gains---for a combined $1.09\text{--}1.25\times$ speedup over \texttt{QMM}.

Transient peak memory in \mlx{} rises by $0.41\text{--}0.74$~GB across $S \le 4{,}096$
(and $0.97\text{--}1.24$~GB at $S=8{,}192$).

\paragraph{Scaling from $S=512$ to $32\text{K}$-length prompts.}
On Llama-3,
below 512 for Q4 and 1024 for dense, \dropks{} falls back to native \mlx{}.
Above these prompt lengths, speedup climbs to a peak of
$1.12\times$ dense and $1.25\times$ Q4 at
$S=8{,}192$ (\Cref{fig:ttft_curve}).

After 8K, in chunked \textbf{long-context prefill}, the amount of time spent in
self-attention grows faster than the gains from SW; this time rises
from 14.6\% at 8K to
25.4\% at 16K and 40.3\% at 32K. As a result, SW is able to accelerate less of
the total execution time of the prefill, and so the speedup is lower past 
8K, though the absolute time savings continue to grow.

In contrast to a single huge prompt, \textbf{Multi-prompt batching ($n_p=4
  \times 2{,}048$)}
combines four 2K-token prompts into an $M=8{,}192$ row matrix to every
linear projection, while keeping quadratic self-attention limited to a 2K
prompt, where it consumes only 4.5\% of runtime. This results in slightly larger
savings than processing a single 8K prompt (\cref{tab:ttft}).

\textbf{Enabling \texttt{SwiGLU} and \texttt{RMSNorm} input fusions (\texttt{+Fuse})} at
$M \ge 4{,}096$ trims another $9\text{--}92$~ms from dense TTFT (reaching
$1.14\times$ and $580$~tok/s at $n_p=4 \times 2{,}048$, and $1.12\times$ /
$510$~tok/s at $S=8{,}192$ in FP16). And, interestingly, even the
Python \texttt{pureMLX} path (\cref{fig:ttft_curve,sec:guide,app:puremlx}) achieves $1.02\text{--}1.06\times$ end-to-end
speedup across $S = 1{,}536\text{--}16\text{K}$.

\paragraph{Alignment, depth selection, and decode fallback.}
\dropks{} avoids regressions outside ideal
power-of-two prefill shapes. First, on the unaligned prompt length $S=3{,}003$,
\textsc{PackCStitch} writes the peeled rows and Strassen quadrants in one pass,
achieving $1.07\times$ speedup with no increase in peak memory ($16.1$~GB).
Second, once \bos{} peeling is enabled at $S=2{,}048$, $k=1$ outperforms $k=2$
because $k=2$'s 256-row alignment peels twice as many remainder rows as $k=1$'s
128-row alignment; \dropks{} therefore keeps $k=1$ until $M \ge 3{,}840$. Third,
during single-token decode ($M=1$), both \kslinear{} and \ksqlinear{} fall back
to native \mlx{} kernels with unchanged generation speed across all models.

\subsection{LLM Numerical Stability and Accuracy}
\label{sec:accuracy-eval}

\begin{table}[t]
\centering
\scriptsize
\caption{65,536-token WikiText-2 test perplexity ($16 \times 4{,}096$ chunks, \bos{} at row~0) on dense \llamathreeshort{} (Native FP16 PPL $= 6.8304$; Native BF16 PPL $= 6.8337$; paired cluster-bootstrap $95\%$ CIs in brackets). \texttt{Part.\ KL} reports mean KL at row~0's partner ($2048$ at $k=1$; worst of $\{1024,2048,3072\}$ at $k=2$, with min Top-1 across partners in \texttt{Part.\ T1}).}
\label{tab:ppl}
\setlength{\tabcolsep}{2.1pt}
\resizebox{\columnwidth}{!}{%
\begin{tabular}{@{}lccccc@{}}
\toprule
Precision \& Mode & $\Delta$PPL [$95\%$ CI] & Top-1 & Mean / $\mathrm{KL}_{\max}$ & Part.\ KL & Part.\ T1 \\
\midrule
Native BF16 (vs.\ FP16) & +0.0033 [+0.0018, +0.0046] & 98.46\% & 0.00039 / 0.032 & 0.0006 & 16/16 \\
SW FP16 $k=1$ (\texttt{peelDown}) & +0.0002 & 99.82\% & 0.00001 / 0.001 & 0.0000 & 16/16 \\
SW FP16 $k=2$ (unscaled) & +0.0002 [$-$0.0003, +0.0007] & 99.69\% & 0.00003 / 0.047 & 0.0049 & 16/16 \\
SW FP16 $k=2$ (\texttt{pow2} scale) & +0.0001 [$-$0.0008, +0.0011] & 99.61\% & 0.00007 / 0.012 & 0.0001 & 16/16 \\
SW FP16 $k=2$ (\texttt{peelDown}) & +0.0005 [+0.0001, +0.0010] & 99.74\% & 0.00003 / 0.005 & 0.0001 & 16/16 \\
SW FP16 $k=2$ (\texttt{peelAll}) & +0.0002 & 99.72\% & 0.00003 / 0.004 & 0.0000 & 16/16 \\
\midrule
SW BF16 $k=1$ (unscaled) & \phantom{+}0.0000 [$-$0.0021, +0.0024] & 98.53\% & 0.00090 / 0.088 & 0.0162 & 16/16 \\
SW BF16 $k=1$ (\texttt{pow2} scale) & +0.0012 & 98.34\% & 0.00124 / 0.302 & 0.0010 & 16/16 \\
SW BF16 $k=1$ (\texttt{peelDown}) & +0.0006 [$-$0.0016, +0.0030] & 98.59\% & 0.00085 / 0.158 & 0.0008 & 16/16 \\
SW BF16 $k=1$ (\texttt{peelDown+Fuse}) & +0.0006 & 98.58\% & 0.00084 / 0.074 & 0.0006 & 16/16 \\
SW BF16 $k=1$ (\texttt{peelAll}) & $-$0.0015 & 98.62\% & 0.00084 / 0.061 & 0.0007 & 16/16 \\
\midrule
\multicolumn{6}{@{}l@{}}{\emph{Uncapped BF16 $k=2$ stress test (exceeding \dropks{}'s $k=1$ BF16 cap):}} \\
SW BF16 $k=2$ (unscaled) & +0.0149 [+0.0106, +0.0198] & 97.65\% & 0.00256 / 3.123 & 0.4464 & 11/16 \\
SW BF16 $k=2$ (\texttt{pow2} scale) & +0.0297 [+0.0211, +0.0391] & 96.6\% & 0.00581 / 1.341 & 0.0141 & 15/16 \\
SW BF16 $k=2$ (\texttt{peelAll}) & +0.0107 [+0.0063, +0.0153] & 97.84\% & 0.00196 / 0.250 & 0.0049 & 16/16 \\
\bottomrule
\end{tabular}}
\end{table}

\begin{table*}[t]
\centering
\scriptsize
\setlength{\tabcolsep}{3.4pt}
\begin{tabular}{@{}lccccccc@{}}
\toprule
& & \multicolumn{2}{c}{\textbf{Apple \mOne{} GPU}} & \multicolumn{4}{c}{\textbf{Apple \mFour{} GPU}} \\
\cmidrule(lr){3-4} \cmidrule(lr){5-8}
Workload / Shape & $k$ & MPS FP16 & \mlx{} \steel{} FP16 & MPS FP16 & \mpsgraph{} BF16 & \mlx{} \steel{} FP16 & \mlx{} \steel{} BF16 \\
\midrule
Attn \texttt{q/o\_proj} ($S=4096$) $\langle 4096^3 \rangle$ & 1/2 & 1.09$\times$ (4299) & 1.09$\times$ (4884) & 1.05$\times$ (7934) & 1.06$\times$ (7962) & 1.07$\times$ (8011) & 1.05$\times$ (7839) \\
Attn \texttt{q/o\_proj} ($M=8192$) $\langle 8192,4096^2 \rangle$ & 1/2 & 1.14$\times$ (4479) & 1.14$\times$ (5079) & 1.07$\times$ (8246) & 1.08$\times$ (8286) & 1.09$\times$ (8248) & 1.06$\times$ (7953) \\
Llama-3 MLP Up ($S=2048$) & 1/2 & 1.10$\times$ (4333) & 1.08$\times$ (5007) & 1.05$\times$ (7962) & 1.05$\times$ (8038) & 1.07$\times$ (7948) & 1.04$\times$ (7753) \\
Odd-$S$ MLP Up ($S=3003$) & 1 & 1.13$\times$ (4227) & 1.07$\times$ (5000) & 1.06$\times$ (8070) & --- & 1.06$\times$ (7960) & 1.06$\times$ (7889) \\
Llama-3 MLP Up ($S=4096$) & 1/2 & 1.14$\times$ (4491) & 1.12$\times$ (5272) & 1.09$\times$ (8395) & 1.08$\times$ (8278) & 1.09$\times$ (8300) & 1.07$\times$ (8070) \\
Llama-3 MLP Down ($S=2048$) & 2 & 1.08$\times$ (4276) & 1.11$\times$ (4943) & --- & --- & 1.08$\times$ (7906) & --- \\
Llama-3 MLP Down ($S=4096$) & 1/2 & 1.15$\times$ (4501) & 1.16$\times$ (5301) & 1.09$\times$ (8363) & 1.05$\times$ (8071) & 1.16$\times$ (8528) & 1.08$\times$ (8019) \\
Large Square $\langle 8192^3 \rangle$ & 1/2 & 1.21$\times$ (4811) & 1.20$\times$ (5680) & 1.18$\times$ (8761) & 1.10$\times$ (8245) & 1.19$\times$ (8955) & 1.10$\times$ (8326) \\
\midrule
3D Batched $4 \times 3072^3$ & 1 & 1.06$\times$ (4199) & 1.09$\times$ (4966) & 1.04$\times$ (7601) & --- & 1.04$\times$ (7779) & 1.05$\times$ (7780) \\
3D Batched $4 \times 4096^3$ & 1 & 1.08$\times$ (4267) & 1.11$\times$ (5087) & 1.06$\times$ (8028) & --- & 1.07$\times$ (8101) & 1.08$\times$ (8122) \\
3D Batched $8 \times (2048,2048,4096)$ & 1 & 1.03$\times$ (4046) & 1.08$\times$ (4924) & 1.01$\times$ (7759) & --- & 1.03$\times$ (7710) & --- \\
\midrule
\texttt{pureMLX} ($k=1$, no custom shaders) & 1 & --- & 1.05--1.12$\times$ & --- & --- & 1.03--1.08$\times$ & 1.05--1.09$\times$ \\
\bottomrule
\end{tabular}
\caption{Standalone GPU GEMM speedups ($t_{\text{best-cubic}}/t_{\text{SW}}$),
  higher is better; the parentheses denote \dropks{} eGFLOP/s.
 The BF16 results limit recursion to $k=1$ steps to preserve accuracy.}
\label{tab:gpu_main}
\end{table*}

\Cref{tab:ppl} evaluates dense \llamathreeshort{} quality over 65{,}536 WikiText-2
tokens. As a reference point, switching native cubic precision from FP16
($6.8304$) to BF16 ($6.8337$) shifts perplexity by $+0.0033$ ($95\%$ CI
$[+0.0018, +0.0046]$) with $98.46\%$ top-1 agreement and $0.00039$ mean KL.

Every \dropks{} configuration perturbs the model less than does switching
between FP16 and BF16: in FP16 $k=2$, \texttt{peelDown} achieves $99.74\%$
top-1 agreement, $0.00003$ mean KL ($14\times$ below native BF16-vs.-FP16), and
$\Delta\text{PPL} = +0.0005$ ($[+0.0001, +0.0010]$); in BF16 $k=1$,
\texttt{peelDown} achieves 98.59\% top-1 agreement, which is indistinguishable
from non-SW BF16's 98.46\% top-1 agreement with FP16 (in other words, the
accuracy losses with SW BF16 are simply dominated by the switch to BF16, not SW).

Because row~0 only mixes with one to three partner tokens per 4{,}096-token chunk, overall corpus perplexity cannot tell the outlier policies apart.
Looking at those partner tokens directly shows what peeling row~0 on \texttt{down\_proj} (\texttt{peelDown}) actually fixes.
Without peeling, row~0's outlier causes a sharp logit error on its partners: \texttt{peelDown} reduces partner~2048's mean KL by $20\times$ in BF16 $k=1$ ($0.0162 \to 0.0008$), and in FP16 $k=2$ it brings all three partner positions ($\{1024, 2048, 3072\}$) down to $\le 0.0001$ mean KL, cutting worst-token KL across the corpus by $10\times$ ($0.047 \to 0.005$).
Fusing \texttt{SwiGLU} and \texttt{RMSNorm} (\texttt{peelDown+Fuse}) halves worst-token BF16 KL again ($0.158 \to 0.074$) because the input sums run in FP32 registers.

The uncapped BF16 $k=2$ stress test at the bottom of \cref{tab:ppl} makes both failure modes visible at 7-bit precision.
Without scaling or peeling (\texttt{unscaled}), forward contamination from row~0 corrupts all three $k=2$ partner positions (mean KL $0.16\text{--}0.45$, flipping top-1 predictions on 4--5 of the 16 chunks).
Power-of-two row rescaling (\texttt{pow2} scale) largely repairs those partner tokens ($15\text{--}16/16$ top-1), but reverse contamination of the downscaled \bos{} sink doubles the corpus perplexity penalty ($+0.0297$ vs.\ $+0.0149$, non-overlapping $95\%$ CIs).
Even when row~0 is peeled on every layer (\texttt{peelAll}), two levels of 7-bit BF16 input additions still add $+0.0107$ perplexity, which is why \dropks{} caps BF16 at $k=1$.
On a 32-prompt long-context passkey retrieval check ($S=4{,}096$, 16-token greedy generation), \texttt{peelDown} matches native passkey exact-match ($32/32$) and first-token predictions ($32/32$) in both FP16 ($k=2$) and BF16 ($k=1$), reproducing $32/32$ of full 16-token continuations in FP16 and $29/32$ ($98.2\%$ token agreement) in BF16.

The accuracy for quantized models is preserved once row~0 is peeled.
On 16K WikiText-2 tokens of \llamathreeshort{}, $|\Delta\text{PPL}|$ vs.\ native
\texttt{QMM} stays within $0.0004$ across Q4/Q8 FP16 and Q4 BF16,
with $98.5\text{--}99.7\%$ top-1 and $100\%$ top-5 agreement.
On 8K WikiText-2 tokens of \qwentwentyseven{} Q4/Q8 (which lacks an explicit
\bos{} token and exhibits moderate \texttt{down\_proj} activations peaking at
$66.5$ on row~0 and $414.0$ at interior delimiters), \texttt{peelDown} keeps
$\Delta\text{PPL}$ under 0.0035, maintaining roughly 98.8\% top-1 and 100\%
top-5 agreement.

\subsection{Standalone GPU GEMM Microbenchmarks}
\label{sec:gpu-eval}

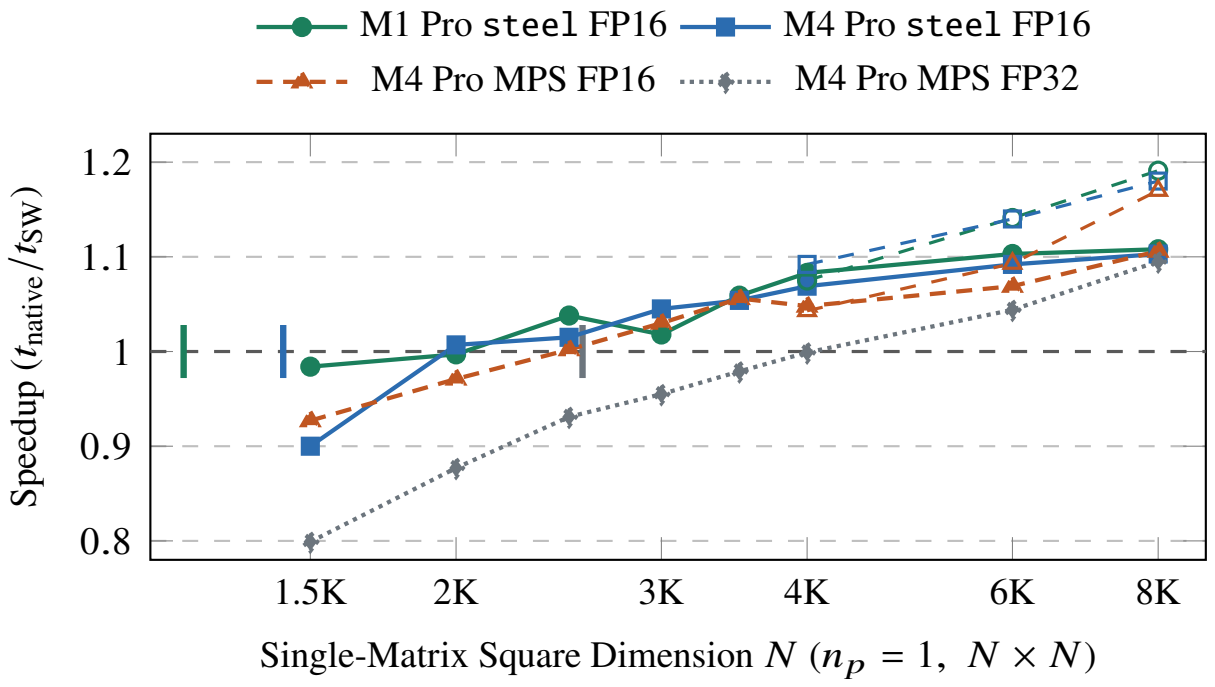
\begin{figure}[t]
\centering
\begin{tikzpicture}
\begin{axis}[
  width=0.98\columnwidth,
  height=4.4cm,
  xmode=log,
  log basis x=2,
  xlabel={Single-Matrix Square Dimension $N$ ($n_p=1,\; N \times N$)},
  ylabel={Speedup ($t_{\text{native}}/t_{\text{SW}}$)},
  xtick={1536,2048,3072,4096,6144,8192},
  xticklabels={1.5K,2K,3K,4K,6K,8K},
  ytick={0.8,0.9,1.0,1.1,1.2},
  ymin=0.78, ymax=1.23,
  xmin=1120, xmax=9000,
  xlabel style={font=\scriptsize},
  ylabel style={font=\scriptsize},
  xticklabel style={font=\scriptsize},
  yticklabel style={font=\scriptsize},
  ymajorgrids=true,
  grid style=dashed,
  legend style={at={(0.5,1.03)}, anchor=south, font=\scriptsize, legend columns=2, draw=none},
]
\draw[dashed, black!65, semithick] (axis cs:1120,1.0) -- (axis cs:9000,1.0);
\draw[color=cKS, very thick]     (axis cs:1196,0.972) -- (axis cs:1196,1.028);
\draw[color=cPure, very thick]   (axis cs:1456,0.972) -- (axis cs:1456,1.028);
\draw[color=cNative, very thick] (axis cs:2629,0.972) -- (axis cs:2629,1.028);
\addplot[color=cKS, thick, mark=*, mark size=1.5pt]
  coordinates {(1536,0.984) (2048,0.997) (2560,1.038) (3072,1.018) (3584,1.059) (4096,1.083) (6144,1.103) (8192,1.108)};
\addplot[color=cPure, thick, mark=square*, mark size=1.4pt]
  coordinates {(1536,0.900) (2048,1.007) (2560,1.015) (3072,1.045) (3584,1.054) (4096,1.069) (6144,1.092) (8192,1.103)};
\addplot[color=cBF, thick, densely dashed, mark=triangle*, mark size=1.7pt]
  coordinates {(1536,0.927) (2048,0.971) (2560,1.002) (3072,1.030) (3584,1.056) (4096,1.048) (6144,1.069) (8192,1.106)};
\addplot[color=cNative, thick, densely dotted, mark=diamond*, mark size=1.7pt]
  coordinates {(1536,0.799) (2048,0.877) (2560,0.931) (3072,0.955) (3584,0.979) (4096,0.999) (6144,1.044) (8192,1.095)};
\addplot[forget plot, color=cKS, semithick, dashed, mark=o, mark options={solid}, mark size=1.6pt]
  coordinates {(4096,1.075) (6144,1.141) (8192,1.191)};
\addplot[forget plot, color=cPure, semithick, dashed, mark=square, mark options={solid}, mark size=1.5pt]
  coordinates {(4096,1.092) (6144,1.140) (8192,1.180)};
\addplot[forget plot, color=cBF, semithick, dashed, mark=triangle, mark options={solid}, mark size=1.8pt]
  coordinates {(4096,1.043) (6144,1.093) (8192,1.170)};
\legend{\mOne{} \steel{} FP16, \mFour{} \steel{} FP16, \mFour{} MPS FP16, \mFour{} MPS FP32}
\end{axis}
\end{tikzpicture}
\caption{Measured single-matrix ($n_p=1$) square crossover on \mOne{} and \mFour{} GPUs.
  Filled markers show fixed $k=1$; open markers ($N \ge 4{,}096$) show $k=2$;
  vertical ticks on the $1.0\times$ line mark idealized $N^* = 26bR$ ($1.20\text{K}$
  \mOne{} FP16, $1.46\text{K}$ \mFour{} FP16, $2.63\text{K}$ \mFour{} FP32 at
  $R_{\text{FP32}}=25$). Measured $k=1$ crossovers sit $\sim 1.4\text{--}1.6\times$
  above idealized $N^*$ due to reduced half-size leaf efficiency, while preserving the
  predicted chip and precision ordering.}
\label{fig:crossgen}
\end{figure}

\begin{table}[t]
\centering
\scriptsize
\setlength{\tabcolsep}{2.2pt}
\resizebox{\columnwidth}{!}{%
\begin{tabular}{@{}llccccc@{}}
\toprule
GPU / Prec. & Shape ($k$) & Q & Native \texttt{QMM} & \texttt{Deq+Steel} & SW / BestCub & Total (eGF/s) \\
\midrule
\mOne{} FP16 & $S=4096$ ($k=2$) & Q4 & 121.2~ms & 0.86$\times$ & 1.12$\times$ & 1.28$\times$ (5085) \\
\mOne{} FP16 & $S=4096$ ($k=2$) & Q8 & 121.3~ms & 0.86$\times$ & 1.13$\times$ & 1.29$\times$ (5124) \\
\mOne{} FP16 & $S=8192$ ($k=2$) & Q4 & 241.5~ms & 0.85$\times$ & 1.17$\times$ & 1.38$\times$ (5493) \\
\mOne{} FP16 & $S=8192$ ($k=2$) & Q8 & 242.3~ms & 0.85$\times$ & 1.18$\times$ & 1.39$\times$ (5513) \\
\mOne{} BF16 & $4{\times}4096$ ($k=1$) & Q4 & 673.8~ms & 1.20$\times$ & 1.12$\times$ & 1.55$\times$ (4430) \\
\mOne{} BF16 & $4{\times}4096$ ($k=1$) & Q8 & 668.1~ms & 1.20$\times$ & 1.12$\times$ & 1.54$\times$ (4427) \\
\midrule
\mFour{} FP16 & $S=4096$ ($k=2$) & Q4 & 71.8~ms & 1.09$\times$ & 1.15$\times$ & 1.25$\times$ (8397) \\
\mFour{} FP16 & $S=4096$ ($k=2$) & Q8 & 73.7~ms & 1.12$\times$ & 1.15$\times$ & 1.28$\times$ (8362) \\
\mFour{} FP16 & $4{\times}4096$ ($k=2$) & Q4 & 286.4~ms & 1.10$\times$ & 1.19$\times$ & 1.30$\times$ (8766) \\
\mFour{} FP16 & $4{\times}4096$ ($k=2$) & Q8 & 300.1~ms & 1.13$\times$ & 1.21$\times$ & 1.36$\times$ (8734) \\
\mFour{} BF16 & $4{\times}4096$ ($k=1$) & Q4 & 296.3~ms & 1.14$\times$ & 1.11$\times$ & 1.26$\times$ (8197) \\
\mFour{} BF16 & $4{\times}4096$ ($k=1$) & Q8 & 296.8~ms & 1.14$\times$ & 1.11$\times$ & 1.26$\times$ (8189) \\
\bottomrule
\end{tabular}}\\[2pt]
\caption{Quantized single-layer GEMM speedups on Llama-3 \texttt{MLP Down}
  ($\langle S, 14336, 4096 \rangle$, \texttt{group\_size=64}). \texttt{SW /
    BestCub} isolates SW's speedup over the fastest dequantized cubic baseline
  (\texttt{Deq+NN} on \mOne{}, \texttt{Deq+Steel} on \mFour{}). The native
\texttt{Deq+Steel} stores the matrix in NT order and encounters a performance
cliff that explicitly transposing into NN format avoids.}
\label{tab:quant_micro}
\end{table}

To see why these end-to-end gains hold across Apple Silicon generations and
backends, we evaluate standalone dense, batched, and quantized GEMMs on \mOne{}
and \mFour{}.

\paragraph{Roofline crossover validation.}
\Cref{fig:crossgen} plots speedups of single square matrix multiplication from $N = 1{,}536$ to
$8{,}192$ with $k=1$ (filled markers) and $k=2$ at $N \ge 4{,}096$ (open
markers).
The cubic-vs-SW crossovers occur consistently 1.4 to 1.6$x$ those predicted
by the roofline crossover model; this happens because the half-sized leaves
executed by SW sustain 6--12\% lower GEMM throughput than the full
$N \times N$ cubic multiplies and because \texttt{addmm} epilogue reads
do not overlap completely with compute. With that extra overhead accounted
for, the curves follow the trends predicted by \cref{eq:ridge}:
\mOne{} and \mFour{} FP16 cross $1.0\times$ near $N \approx 2{,}048\text{--}2{,}560$ and
converge toward the $8/7 = 1.143\times$ ceiling at $k=1$ ($1.10\text{--}1.11\times$ at $8{,}192^3$),
switching to $k=2$ above $N = 4{,}096$ raises $8{,}192^3$ to $1.17\text{--}1.19\times$, and
doubling element size to FP32 ($b=4$, $R_{\text{FP32}}=25$) shifts the \mFour{} MPS
crossover roughly $2\times$ higher to $N \approx 4{,}096$ ($1.10\times$ at $8{,}192^3$).

\paragraph{Dense and 3D batched GPU backends.}
\Cref{tab:gpu_main} compares \dropks{} against the fastest cubic baseline across
MPS, \mpsgraph{}, and \mlx{} \steel{}. On both platforms, \dropks{} speeds up
the fastest native library on the platform by between 1.01--1.21$\times$.

These results also illustrate why we need to process the main SW rows in multiples of
$2^k \cdot 64$: doing so eliminates the unaligned edge penalty for $S=3003$ which
otherwise caused \dropks{} to be slower (0.96$\times$) than native.

\paragraph{Quantized single-layer GEMMs.}
\Cref{tab:quant_micro} breaks down \ksqlinear{}'s single-layer gains on quantized
\texttt{MLP Down} ($\langle S, 14336, 4096 \rangle$).

Just as we saw with the end-to-end model evaluation, on \mFour{},
hoisting dequantization (\texttt{Deq+Steel}) alone provides a 1.09--1.14$\times$
speedup. SW adds another $1.11\times$ at $k=1$ BF16 and
$1.15\text{--}1.21\times$ at $k=2$ FP16, shown in the column \texttt{SW /
  BestCub};
these combine to a total 1.25--1.36$\times$ improvement.

On \mOne{}, naive \texttt{Deq+Steel} becomes bottlenecked by an avoidable
performance cliff for large matrices, running at roughly 0.85$\times$ apple's integrated
\texttt{QMM}. The explicit transpose version \texttt{Deq+NN} avoids that cliff and
shows that SW again provides a speedup of 1.12--1.18$\times$.

\subsection{Fine-Grained MoEs}
\label{sec:moe-eval}

Unlike the coarse 3D batched GEMMs in \cref{tab:gpu_main}, fine-grained local MoE checkpoints split each prompt across dozens of narrow experts.
Combining \texttt{llama.cpp}~\cite{gerganov2023llamacpp} execution profiling of \texttt{Inkling-2-Mini-UD-Q4\_K\_XL} ($26.1$B parameters, 128 experts with top-8 routing, $d=2{,}304$, expert width $d_{\text{ff,exp}}=1{,}152$) on \mOne{} with our roofline criterion (\cref{eq:ridge}) explains why such models do not benefit.

Over $75\%$ of prefill FLOPs execute inside the 128 routed experts, which
receive an average of only 32 tokens ($512 \cdot 8/128$) tokens at
\texttt{llama.cpp}'s default microbatch. These small matrices are roughly 1/24th
the crossover size needed for efficient execution with SW. Even radically boosting
the microbatch size to 12K still falls below the threshold for most matrices
as the narrower expert width (1,152) brings the H(M, K, N) mean down too far.

\section{Related Work}
\label{sec:related}

\paragraph{Fast matrix multiplication on CPUs and GPUs.}
Building on Winograd's 15-addition $2\times 2$ scheme~\cite{winograd1971multiplication,probert1976additive,husslederman1996implementation}, adaptive and parallel CPU frameworks~\cite{dalberto2007adaptive,benson2015framework}, Karstadt and Schwartz's 12-addition alternative basis~\cite{karstadt2020matrix}, Schwartz and Vaknin's low-memory pebbling schedules~\cite{schwartz2023pebbling}, and Ballard et al.'s numerical stability and scaling analyses~\cite{ballard2016stability}, several works have adapted Strassen-family algorithms to GPUs.
Lai et al.~\cite{lai2013strassen} pioneered wrapping cuBLAS calls for SW on pre-Tensor-Core CUDA GPUs, while Huang et al.~\cite{huang2016strassen,huang2020strassen} fused Strassen additions into BLIS buffer-packing routines on x86 CPUs and CUDA GPUs for FP64 and FP32 GEMMs.

As Tensor Core ridge points rose past $150$~FLOPs/byte, unfused wrappers
ceased to pay off on datacenter GPUs. SubCuber~\cite{subcuber2025} overcame that
barrier by synthesizing fused CUDA kernels for Strassen-family algorithms
(primarily SW, alongside classic Strassen and Karstadt--Schwartz). Applied to FP32
CUDA cores and FP16 Tensor Cores on NVIDIA A100 and H200 GPUs, it speed up
MLP-layer matmuls across Phi-4, Qwen-3 32B, and LLaMA-3 405B by up to $16\%$ and
end-to-end TensorRT-LLM prefill by up to $8\%$ while leaving LLM accuracy
evaluation to future work.

Our work extends the Lai et al.\ wrapper approach and complements SubCuber in three ways:
(1)~we show via a roofline crossover model that low-ridge unified-memory Apple
M1--M4 GPUs operate in the regime where a thin wrapper around unmodified GEMM routines wins out of the box;
(2)~we hoist and fuse 4-bit and 8-bit group dequantization into Winograd's weight transform to eliminate per-tile unpacking overhead; and
(3)~we evaluate end-to-end perplexity, bootstrap confidence intervals, and token agreement on 8B and 27B LLMs,
showing how attention-sink outliers~\cite{xiao2024streamingllm,sun2024massive,dettmers2022llmint8} corrupt partner rows and why peeling row~0 avoids both forward and reverse contamination---an accuracy technique that applies to fused GPU compilers as well.

\paragraph{Apple Silicon LLM serving.}
Existing prefill optimizations across the \mlx{}- and Metal-based macOS serving
engines focus on chunk-size tuning, KV-cache prefix reuse, continuous batching,
MoE \texttt{gather\_qmm} kernels, and distributed prefill over Thunderbolt.
\dropks{} operates as a three-line model-layer patch for \mlxlm{}; adopting its dispatch rules (\cref{tab:dispatch}) inside \mlx{} \steel{} or MPS/\mpsgraph{} would extend those gains automatically to downstream MLX/MPS engines.

\section{Conclusion}
\label{sec:conclusion}

Because unified-memory M1--M4 Apple Silicon GPUs operate a lower ridgeline
FLOPs/byte than discrete GPUs,
a thin in-place Strassen--Winograd wrapper around unmodified GEMMs delivers practical speedups without a custom GEMM micro-kernel compiler.
Across Metal MPS, \mpsgraph{}, and \mlx{} \steel{} on \mOne{} and \mFour{},\dropks{} speeds up standalone dense and coarse 3D batched GEMMs ($N \ge
3{,}072$) by $1.04\text{--}1.21\times$ over the fastest cubic baseline, and,
together with hoisting of dequantization, speeds up prefill on models such as
quantized Qwen 3.8 by 1.1 to 1.21$\times$. The \bos{} row peeling approach successfully
avoids the cross-row floating point accuracy drop that Strassen-style approaches
can otherwise cause, making this a practical approach for speeding up local
inference on M1 through M4-generation Apple Silicon devices.

The code for this project is available at\\
\url{https://github.com/efficient/dropsw}

\section*{Acknowledgements}
The code for this project, including both the C++ shaders and the experimental code,
was written with extensive use of Google's Gemini 4
AI model. The experiments were run using the model to orchestrate them.

This project was supported by the Carnegie Mellon University Parallel Data Lab
\url{https://pdl.cmu.edu/}.

{\footnotesize
\bibliographystyle{plain}
\bibliography{refs}
}

\appendix

\section{GPU Library Design Details}
\label{app:gpu}
\paragraph{GPU design choices.}
Several implementation details matter for performance and memory use:
\begin{itemize}
\item \textbf{On-the-fly \textsc{FusedWT} vs.\ precomputed weights:}
  Precomputing Winograd's weight combinations across recursion levels
  yields only an extra $1\text{--}4\%$ speedup in FP16 ($6\text{--}18\%$ on more bandwidth-sensitive \mOne{} BF16/FP32 shapes) while expanding permanent weight
  RAM by $1.75\times$ at $k=1$ and $3.06\times$ at $k=2$.
  In our C++ MPS driver, \textsc{FusedWT} and intermediate products reuse a
  single pre-allocated scratch buffer ($150\text{--}250$~MB for $4{,}096\text{--}8{,}192$ shapes) ordered by low-memory pebbling
  schedules~\cite{schwartz2023pebbling} so intermediate storage stays below one
  matrix footprint. In Python \mlx{}, where operators allocate buffers from
  \mlx{}'s caching allocator (and \texttt{dequant\_fused\_WT} materializes seven
  quarter-weight blocks transiently), dense peak memory rises by $0.0\text{--}0.5$~GB
  for $S \le 4{,}096$ and $0.8\text{--}1.2$~GB at $S = 8{,}192\text{--}16\text{K}$
  (\cref{tab:ttft}) with zero permanent weight RAM overhead.
\item \textbf{Hybrid $7 \times \text{Batch7}$ vs.\ full batching or serial execution at $k=2$:} Running all 49 leaf GEMMs one by one (\texttt{Serial49}) reads unmodified quadrants in place, but launches 49 smaller kernels that underutilize the 16--20 GPU cores when $m_\ell \le 1{,}024$. Conversely, batching all 49 leaves into one 3D GEMM (\texttt{Batch49}) forces contiguous copies of the unmodified quadrants ($43\%$ extra traffic) and enlarges the temporary batch stack $7\times$ (well beyond the estimated $\sim 24$~MB \mOne{} / $\sim 32$~MB \mFour{} System Level Cache even at $7\times$ smaller Hybrid sizes of $44\text{--}84$~MB). Our \emph{Hybrid $7 \times \text{Batch7}$} schedule keeps the outer $k=1$ split in place and batches only the 7 inner leaves of each outer sub-problem, improving core occupancy and eliminating 42 kernel launches without copying outer quadrants. On \mlx{} \steel{} at $8{,}192^3$ ($m_\ell=2{,}048$), where each leaf already saturates the GPU and three 7-leaf $2{,}048^2$ stacks ($168$~MB) add copy traffic, \dropks{} switches back to \texttt{Serial49} (whereas MPS retains Hybrid $7 \times \text{Batch7}$).
  \item \textbf{\texttt{NN} layout on MPS vs.\ \texttt{NT} on \mlx{} \steel{}:} \mps{} is $4.4\text{--}8.7\%$ slower when transposing the right operand (\texttt{NT}) on \mFour{} and $19.4\%$ slower on \mOne{} \texttt{MLP Down} ($144.7$ vs.\ $121.2$~ms), whereas \steel{} is faster in \texttt{NT} layout (outside \mOne{}'s large-$K$ \texttt{NT} cliff). We therefore use \texttt{NN} for MPS and \texttt{NT} for \mlx{}.
  \item \textbf{Quantized baseline throughput and fused input kernels:} On group-quantized weights (group size $32$ or $64$), per-tile unpacking in \mlx{}'s built-in \texttt{quantized\_matmul} (\texttt{QMM}) limits sustained throughput to $6.5\text{--}6.8$~TFLOP/s on \mFour{} and $4.0$~TFLOP/s FP16 ($2.85$~TFLOP/s BF16) on \mOne{}, whereas unpacking once in \texttt{dequant\_fused\_WT} (\cref{sec:quant-design}) lets all $7^k$ leaves execute at full dense \steel{} speed. Similarly, for $M \ge 4{,}096$, \texttt{fused\_swiglu\_A} and \texttt{fused\_rmsnorm\_A} fold the preceding activation or normalization pass directly into \textsc{FusedA} ($1.21\text{--}1.76\times$ faster than separate compiled passes on \mOne{} and \mFour{}), saving $11.7$~GB of calculated activation read/write traffic across a 32-layer $S=4{,}096$ prefill while computing Winograd's input additions in FP32 registers.
  \item \textbf{Mixed-precision output accumulation on MPS and \mpsgraph{}:} On \mOne{} MPS, writing FP32 outputs from FP16 inputs (\texttt{F16->F32}) halves relative Frobenius error ($1.54\times 10^{-3} \to 7.37\times 10^{-4}$ at $k=1$; $4.06\times 10^{-3} \to 2.08\times 10^{-3}$ at $k=2$) and raises effective throughput by $1.09\times$ ($4.31$ vs.\ $3.95$~eTFLOP/s) by skipping FP16 output conversion. By contrast, recombining BF16 leaf outputs in FP32 (\texttt{BF16->F32} in \mpsgraph{}) barely changes error ($7.94\times 10^{-3} \to 7.67\times 10^{-3}$ at $k=1$; $2.11\times 10^{-2} \to 2.04\times 10^{-2}$ at $k=2$), confirming that 7-bit rounding in the input additions dominates.
  \item \textbf{Graph variants without custom shaders:} To see how much of the speedup requires custom Metal shaders, we also wrote a 25-line \mpsgraph{} DAG for \mFour{} BF16 (which beats explicit 3D batching in \mpsgraph{}, $58.1$ vs.\ $60.6$~ms on \texttt{MLP Up}, because the graph compiler fuses the unbatched DAG without copying unmodified quadrants) and a 60-line Python version (\texttt{pureMLX}, \cref{app:puremlx}) using \texttt{@mx.compile} and \texttt{mx.addmm}. The \mpsgraph{} DAG comes within $1\text{--}4\%$ of our custom-shader MLX wrapper on BF16, while \texttt{pureMLX} comes within $2\text{--}7\%$ on standalone GEMMs ($3\text{--}5\%$ end-to-end).
\end{itemize}

\subsection{Platform Quirks and Workarounds}
\label{app:quirks}

Building \dropks{} on two Apple Silicon generations uncovered four library bugs and performance cliffs that needed workarounds (items~1--2 observed on macOS~26.4.1 and worked around unconditionally; items~3--4 verified across both macOS~26.4.1 and~26.7.3):
\begin{enumerate}
  \item On macOS~26.4.1, \mps{} fails an internal assertion on \texttt{MPSDataTypeBFloat16}, so BF16 must go through \mpsgraph{} or \mlx{}.
  \item On macOS~26.4.1, calling \mps{} with \texttt{batchSize > 1} and a non-zero buffer byte \texttt{offset} silently produces wrong outputs (relative error $\approx 2.0$). Our 3D batched MoE path avoids this bug by keeping \texttt{offset=0} on separate sum buffers and indexing unmodified quadrants through MPS's \texttt{left}-, \texttt{right}-, and \texttt{resultMatrixOrigin} coordinates.
  \item Calling \mps{} on a single row (\texttt{resultRows=1} for a peeled \bos{} token on $\langle 1, 14336, 4096 \rangle$) hits a $40.8$~ms ($2.9$~GFLOP/s) GEMV fallback cliff on \mOne{} ($5.1\times$ slower than multiplying 256 rows at $8.0$~ms). Merging the head and tail remainders into a single 256-row strip via \texttt{MTLBlitCommandEncoder} avoids this single-row fallback cliff on \mOne{} ($150.3 \to 109.4$~ms on \texttt{MLP Down}) and saves an extra $\sim 0.5$~ms on \mFour{} ($59.2 \to 58.7$~ms) by reading $W$ once instead of twice.
  \item Passing 2D strided array slices into \mlx{}'s custom kernel interface (\texttt{mx.fast.metal\_kernel}) triggers hidden contiguous copies; passing explicit row offset, column offset, and leading-dimension arguments avoids all six copies at $k=2$.
\end{enumerate}

\section{Why \texorpdfstring{$2 \times 2$}{2x2} Strassen--Winograd Over Alternatives}
\label{app:why2x2}

\paragraph{Strassen--Winograd vs.\ multi-pass Karstadt--Schwartz on GPU.}
Karstadt and Schwartz~\cite{karstadt2020matrix} factor Winograd's $2\times 2$
bilinear operators into a global recursive basis change $(\phi_A, \phi_B,
\phi_C^{-1})$ followed by a 12-addition decomposition (for example, $\phi_A$
replaces $A_{10}$ with $S_2 = A_{10} + A_{11} - A_{00}$, leaving $S_1, S_3, S_4$
as single two-quadrant sums). At $k=1$, folding $(\phi_A, \phi_B, \phi_C^{-1})$
into \textsc{FusedA}, \textsc{FusedWT}, and \textsc{PackCStitch} produces the exact
same seven matrix products as standard-basis SW.
At $k=2$, however, the recursive basis transform $\phi_A^{\otimes 2} = (\phi_A \otimes I_2)(I_2 \otimes \phi_A)$ modifies the $(1,0)$ sub-block \emph{inside} every outer quadrant $A_{00}, A_{01}, A_{11}$, so those outer quadrants can no longer be passed directly in place to an unmodified 2D-strided GEMM unless $\tilde{A} = \phi_A^{\otimes 2}(A)$ is materialized first (conversely, deferring $\phi_A$ into each level's on-the-fly sum pass to keep raw quadrants in place algebraically recovers standard-basis SW).
Consequently, standard-basis SW reads the three unmodified quadrants in place at both levels and moves $2 + 7 \cdot \frac{2}{4} = 5.50\,(MK + NK)$ elements across input transforms, whereas materializing $\phi_A^{\otimes 2}(A)$ and $\phi_B^{\otimes 2}(W)$ ($2.0$ elements) before outer and inner 3-sum passes ($1.75 + 7 \cdot \frac{7}{16} = 4.8125$ elements) moves $6.8125\,(MK + NK)$ elements while saving only register-level \texttt{FADD}s inside bandwidth-bound shaders.
Moreover, for 4-bit and 8-bit group-quantized LLM weights, $\phi_B$ cannot be pre-applied offline without mixing incompatible per-group scales and biases, whereas \texttt{dequant\_fused\_WT} forms the outer Winograd combinations on the fly during unpacking.

\paragraph{Asymptotically faster and border-rank schemes.}
For several reasons, we also do not adopt newer,
asymptotically faster decompositions such as Smirnov~\cite{smirnov2013bilinear} ($\langle 3,3,6;
40\rangle$, which multiplies $3\times 3$ by $3\times 6$ blocks in 40 scalar
multiplications), Pan's trilinear
schemes~\cite{pan1980trilinear}, or border-rank constructions~\cite{bini1979border}.
First, the exact schemes require non-power-of-two sized base blocks, which
align poorly with power-of-two GPU tile sizes and common LLM dimensions.
They also require substantially more additions, which pushes their crossover
point well beyond practical LLM shapes (SubCuber came to the same conclusion).

We also implemented and evaluated batched border-rank constructions based on shared-leg separation (Lemma~5.1 of~\cite{shpilka2026oai}), combining unit-circle Bini interpolation~\cite{bini1979border}, exact Pan base tensors~\cite{pan1980trilinear}, and three-\texttt{dgemm} Gauss complex multiplication.
While that implementation outperformed multi-threaded \accel{} \texttt{cblas\_zgemm} by $17\text{--}20\%$ on paired complex FP64 multiplies ($I_2 \otimes \langle 4096, K, 4096 \rangle$), it cannot compete with native real FP32 or FP16 GEMM for three reasons:
(1)~on Apple Silicon, FP32 \texttt{cblas\_sgemm} is $3.1\text{--}5.2\times$ faster than FP64 \texttt{cblas\_dgemm}, ruling out emulating real multiplication in FP64;
(2)~evaluating small-$\varepsilon$ border-rank approximations loses roughly half the mantissa bits to cancellation, breaking FP32 and FP16 accuracy; and
(3)~lifting the construction to exact real arithmetic pushes the break-even size past $N \ge 32{,}768$.
Real-valued $2\times 2$ SW with $\{0,\pm 1\}$ coefficients avoids all three issues and executes directly in FP32, FP16, and BF16.

\section{Practitioner's Guide}
\label{sec:guide}
\label{sec:dispatch}

\begin{table*}[t]
\centering
\scriptsize
\caption{Recommended dispatch policy for Apple Silicon GPU linear algebra backends (\mOne{}--\mFour{} MPS, \mpsgraph{}, and \mlx{} \steel{}).}
\label{tab:dispatch}
\setlength{\tabcolsep}{3.8pt}
\resizebox{\textwidth}{!}{%
\begin{tabular}{@{}llll@{}}
\toprule
Backend / Precision & Trigger Shape & Depth & Schedule and Safeguards \\
\midrule
GPU FP32 & $M{\ge}3840$, $K,N{\ge}4096$ & $k=1$ & On-the-fly \textsc{FusedWT}
(no extra weight RAM), align $64\cdot 2^k$, merged \texttt{[head; tail]} peel \\
GPU FP16 & $M{\ge}1536$, $K,N{\ge}2048$ & $k=1$ & On-the-fly \textsc{FusedWT}
(no extra weight RAM), align $64\cdot 2^k$, \texttt{peel\_head=1} on \texttt{down\_proj} \\
GPU FP16 (large) & $M{\ge}3840$, $K,N{\ge}4096$ & $k=2$ & Hybrid $7{\times}\text{Batch7}$ (MPS, or \steel{} $m_\ell{\le}1024$) / \texttt{Serial49} (\steel{} $m_\ell{\ge}2048$); optional \texttt{SwiGLU}/\texttt{RMSNorm} fuse ($M{\ge}4096$) \\
GPU BF16 (\mOne{}--\mFour{}) & $M{\ge}1536$, $K,N{\ge}2048$ & $k=1$ & Cap at $k=1$; 8-wide \texttt{uint4} BF16 loads with IEEE RNE rounding; \texttt{peel\_head=1} on \texttt{down\_proj} \\
GPU Q4 / Q8 (\texttt{QMM}) & $M{\ge}768$, $K,N{\ge}2048$ & $k=1/2$ & On-the-fly \texttt{dequant\_fused\_WT} ($k=2$ for FP16 at $M{\ge}3840$; cap BF16 at $k=1$); \texttt{QMM} for peel \\
GPU 3D Batched / Coarse MoE & $M_{\text{exp}}{\ge}1536\text{--}2048$, $K,N{\ge}2048$ & $k=1$ & In-place 3D schedule ($M_{\text{exp}}{\ge}1536$ \mOne{}, ${\ge}2048$ \mFour{}; \texttt{matrixOrigin}, \texttt{offset=0} on MPS) \\
Decode / Small / Fine MoE & $M < 768$ (quant.) / $1536$ (dense) & $k=0$ & Fall back to native GEMM or \texttt{QMM} (no decode regression) \\
\bottomrule
\end{tabular}}
\end{table*}

\Cref{tab:dispatch} consolidates a set of thresholds for when to invoke or
bypass \dropks{} and which scheduling is optimal for those parameters.

\textbf{When to enable \dropks{}:} Long-prompt prefill (RAG, document QA, codebase ingestion) or multi-prompt batching on dense 7B--70B+ models on \mOne{}--\mFour{} Macs, with \texttt{prefill\_step\_size} set to $4{,}096$ (or $8{,}192$). On quantized checkpoints, roughly half of the end-to-end gain comes from hoisting weight dequantization and half from SW (\cref{tab:quantized}).

\textbf{Future work}: With increasing rooflines in more recent generations
of Apple Silicon (M5 and M6), taking advantage of Strassen-family
multiplication algorithms will likely require fusing Winograd quadrant sums
directly into \steel{}'s tile loader. Investigating whether that fusion alone
suffices or whether a more extensive SubCuber-like compiler infrastructure is
needed will likely be promising.

\section{Shader-Free \texttt{pureMLX} Reference Implementation}
\label{app:puremlx}

The Python listing below implements $k=1$ SW for $C = A W^\top$ (\texttt{NT} layout) in \mlx{} without custom Metal shaders. \texttt{@mx.compile} fuses the $\{0, \pm 1\}$ quadrant combinations into single-pass elementwise kernels, while \texttt{mx.addmm} folds six of the seven output additions into \steel{}'s GEMM epilogue:

\begin{lstlisting}
import mlx.core as mx

@mx.compile
def _sw_A_sums(A):
    hm, hk = A.shape[0] // 2, A.shape[1] // 2
    A00, A01 = A[:hm, :hk], A[:hm, hk:]
    A10, A11 = A[hm:, :hk], A[hm:, hk:]
    S1 = A10 + A11
    S2 = S1 - A00
    S3 = A00 - A10
    S4 = A01 - S2
    return S1, S2, S3, S4

@mx.compile
def _sw_WT_sums(W):
    hn, hk = W.shape[0] // 2, W.shape[1] // 2
    W00, W01 = W[:hn, :hk], W[:hn, hk:]
    W10, W11 = W[hn:, :hk], W[hn:, hk:]
    T1 = W10 - W00
    T2 = W11 - T1
    T3 = W11 - W10
    T4 = T2 - W01
    return T1, T2, T3, T4

@mx.compile
def _sw_c11(U3, U25, U2):
    return (U3 - U2) + U25

def pure_sw_linear_k1(A, W, peel_head=0):
    M, K = A.shape
    N = W.shape[0]
    mainM = ((M - peel_head) // 128) * 128
    if (M < 1536 or mainM <= 0 or min(K, N) < 2048
            or (K % 2 != 0) or (N % 2 != 0)):
        return mx.matmul(A, W.T)
    t0 = peel_head + mainM
    Am = A[peel_head:t0, :]
    hm, hk, hn = mainM // 2, K // 2, N // 2
    S1, S2, S3, S4 = _sw_A_sums(Am)
    T1, T2, T3, T4 = _sw_WT_sums(W)
    A00, A01, A11 = Am[:hm, :hk], Am[:hm, hk:], Am[hm:, hk:]
    W00, W01, W11 = W[:hn, :hk], W[:hn, hk:], W[hn:, hk:]
    P1  = mx.matmul(A00, W00.T)
    C00 = mx.addmm(P1, A01, W01.T)
    U2  = mx.addmm(P1, S2, T2.T)
    U3  = mx.addmm(U2, S3, T3.T)
    C10 = mx.addmm(U3, A11, T4.T, alpha=-1.0, beta=1.0)
    U25 = mx.addmm(U2, S1, T1.T)
    C01 = mx.addmm(U25, S4, W11.T)
    C11 = _sw_c11(U3, U25, U2)
    Cm = mx.concatenate(
        [mx.concatenate([C00, C01], axis=1),
         mx.concatenate([C10, C11], axis=1)], axis=0)
    if peel_head == 0 and t0 == M:
        return Cm
    if t0 == M:
        Ch = mx.matmul(A[:peel_head], W.T)
        return mx.concatenate([Ch, Cm], axis=0)
    if peel_head == 0:
        Ct = mx.matmul(A[t0:], W.T)
        return mx.concatenate([Cm, Ct], axis=0)
    A_ht = mx.concatenate([A[:peel_head], A[t0:]], axis=0)
    C_ht = mx.matmul(A_ht, W.T)
    return mx.concatenate(
        [C_ht[:peel_head], Cm, C_ht[peel_head:]], axis=0)
\end{lstlisting}

\end{document}